\documentclass[11pt, a4paper]{article}
\usepackage[utf8]{inputenc}
\usepackage[T1]{fontenc}
\usepackage{lmodern} 
\usepackage[margin=2cm]{geometry} 
\usepackage{multicol} 
\usepackage{parskip} 
\usepackage{caption}
\usepackage{booktabs}
\usepackage{float}
\usepackage{microtype}

\usepackage{amsmath,amssymb}
\usepackage{empheq}
\usepackage{stmaryrd}

\usepackage{graphicx}
\usepackage{caption}
\usepackage{subcaption}
\usepackage{xcolor}
\usepackage{booktabs}
\usepackage{tabularx}
\usepackage{array}
\newcolumntype{L}{>{\raggedright\arraybackslash}X}

\usepackage{authblk}

\usepackage{titlesec}

\usepackage{standalone}
\usepackage{tikz}
\usetikzlibrary{arrows.meta,calc,decorations.markings}

\usepackage[
  style=numeric-comp,
  sorting=none,
  backend=biber,
  maxbibnames=6,
  minbibnames=3,
  giveninits=true,
  url=false,
  isbn=false,
  eprint=true
]{biblatex}

\usepackage[
  colorlinks=true,
  linkcolor=blue,
  citecolor=blue,
  urlcolor=blue
]{hyperref}

\newsavebox{\EvidenceStatusHeader}
\titleformat{\section}
  {\large\bfseries}
  {\thesection.}
  {0.45em}
  {}

\titleformat{\subsection}
  {\normalsize\bfseries}
  {\thesubsection.}
  {0.45em}
  {}

\titlespacing*{\section}{0pt}{2.2ex plus 0.8ex minus 0.2ex}{0.9ex plus 0.2ex}
\titlespacing*{\subsection}{0pt}{1.8ex plus 0.6ex minus 0.2ex}{0.5ex plus 0.2ex}
\titlespacing*{\paragraph}{0pt}{0.5ex plus 0.5ex minus 0.2ex}{1em}
\AtBeginDocument{\setlength{\parskip}{0.3\baselineskip plus 2pt}}
\makeatletter
\g@addto@macro\normalsize{%
  \setlength{\abovedisplayskip}{7pt plus 2pt minus 3pt}%
  \setlength{\belowdisplayskip}{7pt plus 2pt minus 3pt}%
  \setlength{\abovedisplayshortskip}{0pt plus 2pt}%
  \setlength{\belowdisplayshortskip}{4pt plus 2pt minus 2pt}}
\makeatother
\AtBeginDocument{\normalsize}

\newcommand{\un}[1]{\ensuremath{\,\mathrm{#1}}} 
\newcommand{\thnn}{\texttt{th\_nn}} 
\newcommand{\ratenn}{\texttt{rate\_nn\_raw}} 
\newcommand{\thone}{\ensuremath{\theta_1}} 
\newcommand{\erfc}{\operatorname{erfc}}
\newcommand{\softplus}{\operatorname{softplus}}
\newcommand{\rec}{\mathrm{rec}}

\title{Diagnosing mean-field reductions of spiking networks with machine learning: from single-neuron fits to network forecasts
}

\vspace{-0.9cm}

\author[1,2,*]{Yannaël Bossard}
\author[1]{Axel Even}
\author[1]{Hugo M. Martin}
\author[1]{Alain Destexhe}

\affil[1]{%
  Paris-Saclay Institute of Neuroscience (NeuroPSI), CNRS,
  Paris-Saclay University, Saclay, 91400, Île-de-France, France.
}

\affil[2]{%
  Université Paris-Saclay, École Normale Supérieure Paris-Saclay,
  91190 Gif-sur-Yvette, France.
}

\affil[*]{%
  \textit{Corresponding author:}
  \href{mailto:yannael.bossard@ens-paris-saclay.fr}
       {yannael.bossard@ens-paris-saclay.fr}
}

\date{}

\begin{document}

\maketitle

\vspace{-0.86cm}

\begin{center}
    \begin{minipage}{0.95\textwidth}
        \small
        \textbf{Abstract} -- A transfer function that predicts single-neuron firing more accurately can give a worse forecast of population activity. We traced this reversal by replacing individual components of a first-order mean field with small neural networks and testing four-second forecasts of excitatory and inhibitory firing rates and mean adaptation in a recurrent network of adaptive exponential integrate-and-fire neurons. Replaying recorded synaptic arrivals into isolated neurons revealed one source of error. At matched mean input rates, excitatory cells fired more slowly under recurrent input than under the independent Poisson input used for calibration. We derived three transfer functions that incorporate measured recurrent input statistics. At the reference physiology, they reduced forecast loss by 40-60\,\% without fitting population trajectories. 
        Open-loop tests at observed network states revealed that accurate forecasts can conceal substantial compensating errors. Without adaptation, spike timing lowered the excitatory response, while averaging over neurons with different mean inputs raised it by nearly the same amount. Consequently, accounting for timing alone disrupted this cancellation and worsened forecasts. Improving the description of one mechanism can therefore expose errors that a simpler model had concealed.
        Fitting the original effective threshold directly to network trajectories reduced forecast loss by 76\,\% and achieved nearly the same accuracy as learning the transfer functions themselves. Learning the full population dynamics brought forecast loss close to the benchmark's noise floor. Remarkably, A simple correction for each network's observed prestimulus resting level recovered 94\,\% of the additional gain from learning the full dynamics, bringing the refitted threshold model close to the learned field in forecast accuracy. The network-fitted models generalized to new connectivity realizations at the reference physiology, and targeted threshold refits recovered much of the accuracy lost when adaptation or synaptic decay changed, motivating calibration across a wider range of settings for transferability.
        These results demonstrate how learned models can diagnose the limitations of mechanistic reductions, uncover compensating errors and guide the development of more accurate transfer functions. They also offer a practical route to replacing individual components or entire mean fields by learning from data effects that are difficult to capture analytically.
        \par\vspace{0.40em}
    \end{minipage}
\end{center}

\begin{center}
    \centering
    \includegraphics[width=0.99\linewidth]{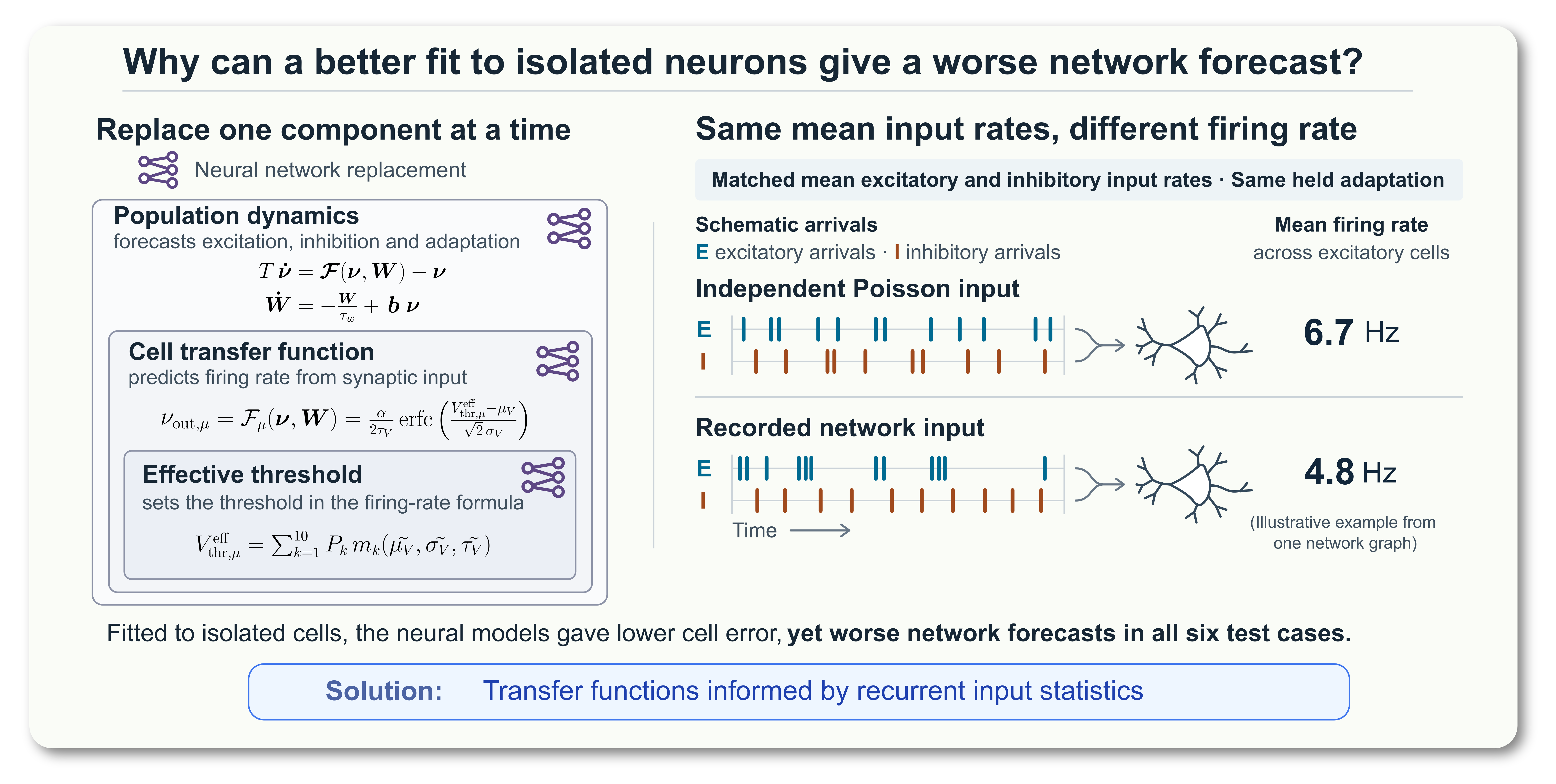}
    \vspace{0.01cm} 
\end{center}

\newpage

\section{Introduction}

Models of large-scale brain activity replace each population of neurons by a few variables, typically its firing rate \cite{wilson1972excitatory, brunel2000dynamics, wong2006recurrent, montbrio2015macroscopic}. Such mean-field models help toward the goal of understand how billions of neurons process information, bridging microscopic biophysics rules to macroscopic, and making  whole-brain simulation tractable \cite{sacha2025computational}. For networks of conductance-based adaptive exponential integrate-and-fire (AdEx) neurons \cite{brette2005adaptive}, a widely used family
combines the master-equation formalism of El Boustani and Destexhe \cite{el2009master} with a semi-analytical \emph{transfer function} (TF): the stationary firing rate of one neuron as a function of the rates of its excitatory and inhibitory inputs \cite{zerlaut2018modeling,di2019biologically, bossard2026mechanistic}. The input rates are first converted into the mean, standard deviation and autocorrelation time of the membrane potential $(\mu_V, \sigma_V, \tau_V)$, assuming independent Poisson inputs \cite{kuhn2004neuronal,richardson2005synaptic}. An effective threshold fitted to simulated isolated neurons then converts these three moments into a rate. Other reductions start from different approximations \cite{montbrio2015macroscopic,augustin2017low,schwalger2017towards}; a recent review compares their domains of validity \cite{bossard2026mechanistic}.

Such a reduction is a chain of approximations. The neuron is characterised in isolation: its inputs are assumed independent and Poisson; all neurons of a population are assumed homogeneous and are assumed to receive the same average input; the population rate is assumed to relax towards the TF with a fixed time constant; and adaptation is carried by one population-averaged variable \cite{bossard2026mechanistic}. When a forecast departs from the spiking network, several of these approximations can account for the same error, and improving the model requires knowing which one to change. An usual remedy is a more careful fit of the TF to isolated neurons, which presumes that the cellular fit is one of the weak approximations.

Previous studies have learned reduced models of population dynamics directly from spiking-network simulations, including a mean field for networks of quadratic integrate-and-fire (QIF) neurons \cite{breyton2025data} and an equation for mean synaptic activity in an integrate-and-fire network \cite{settmacher2026data}. Here, we use statistical learning models as surrogates to ask which parts of an existing reduction need to change, and to estimate margin of improvement. The idea is to replace one specified part of the mean field by a flexible function, refit it, and measure how much of the error disappears while everything else is held fixed. The conductance-based AdEx model is useful for this purpose because its reduction makes explicit how synaptic inputs determine a cell's firing rate and how those rates drive population activity \cite{bossard2026mechanistic}. A multilayer perceptron (MLP) can approximate any continuous function on a compact domain \cite{hornik1991approximation}, so in principle the gain obtained by freeing a component bounds what a better hand-built version of that component could gain. This strategy draws on scientific machine learning (SciML) and discrepancy modelling \cite{rackauckas2020universal,elgazzar2024universal,ebers2024discrepancy} and builds on data-driven approaches that fit transfer functions to simulated single-neuron responses \cite{spaeth2024model} or use spiking-network simulations to learn population vector fields \cite{breyton2025data}, estimate effective parameters \cite{rene2020inference}, and infer closure terms \cite{chesebro2025scientific}. Our use is diagnostic: we compare the gain from refitting the effective threshold, learning the transfer functions, and learning the full population dynamics. The learned alternatives provide an empirical benchmark for the accuracy attainable from the observed state and drive, and allow measurement of where the mechanistic model has room to improve. They are not here proposed as its replacement, though our results showed promising capabilities for learned models to replace part, or entire, of vector fields. One limit shapes how we read every comparison. Universality of MLPs is a property of the function class, not of a particular fit: a learned component that does worse than the original says nothing about the model, and a tie is inconclusive without further analysis; only a gain shows that more accuracy was available. We therefore check that the learners recover a known dynamics (Appendix~\ref{app:learners}) and quantitatively evaluate the performance against sampling errors of the spiking-network of reference.

We study one recurrent network of 10,000 AdEx neurons and its first-order mean field (MF1), and score four-second forecasts of the excitatory rate, the inhibitory rate and the mean adaptation current from a start that uses past observations only. Five questions are taken in order. (i)~If the single-cell TF becomes more accurate, does the same mean field forecast the network more accurately? It does not: neural networks that fit isolated cells to within their sampling error forecast the network worse than the standard quadratic threshold (Fig.~\ref{fig:cells}). (ii)~What does a neuron inside the network receive? Replaying recorded synaptic arrivals into isolated neurons shows that recurrent input is not independent Poisson input, and that the difference changes the firing rate by several \un{Hz} at equal mean rates. This motivates three TFs that read the statistics of recurrent input from the state of the mean field (Fig.~\ref{fig:inputlaw}). (iii)~How much error can be recovered by fitting network trajectories directly, and which part of the model needs the flexibility? A network-fitted threshold recovers most of it, a flexible neural TF adds very little, and a free three-variable field adds little more than a constant offset (Fig.~\ref{fig:netfits}). (iv) We then ask whether these answers survive a change of adaptation strength or of a synaptic time constant made without recalibration, and found that it does only in part, and differently for each model (Fig.~\ref{fig:transfer}). (v) Finally, we couple copies of each frozen mean field on a small grid to ask how much an isolated node's response tells us about pulse transmission between nodes. The isolated response largely predicts attenuation over the first link, while models with similar responses at the stimulated node can differ substantially in the fraction of the signal transmitted further downstream (Fig.~\ref{fig:grid_propagation}).

\section{Methods}

\subsection{Spiking network}

The network (Table~\ref{tab:params}) contains $N_E=8{,}000$ regular-spiking (RS) excitatory and $N_I=2{,}000$ fast-spiking (FS) inhibitory AdEx neurons with conductance-based synapses, a configuration used in earlier mean-field studies \cite{zerlaut2018modeling,di2019biologically}. The exponential spike-initiation term in AdEx offers a consistent representation of the sharp exponential rise measured in the dynamic current-voltage curves of cortical neurons \cite{badel2008dynamic}. The membrane potential $V$ and the adaptation current $w$ of a neuron obey
\begin{align}
C_m\,\frac{dV}{dt} &= g_L(E_L-V)+g_L\Delta_T\,e^{(V-V_T)/\Delta_T}
                    +g_e(E_e-V)+g_i(E_i-V)-w, \label{eq:adex}\\
\tau_w\,\frac{dw}{dt} &= a\,(V-E_L)-w, \qquad
\tau_s\,\frac{dg_s}{dt} = -g_s \quad (s\in\{e,i\}), \label{eq:adex2}
\end{align}
and each presynaptic spike of type $s$ increments $g_s$ by $Q_s$. When $V$ reaches $V_{\mathrm{cut}}=V_T+5\Delta_T$ a spike is emitted, $V$ is reset to $V_r$ and held there for the refractory period, and $w$ is incremented by $b$. Only RS neurons adapt ($b=b_E$), and $a=0$. Each ordered pair of distinct neurons is connected with probability $p=0.05$, without delay, so a neuron has on average $K_e=pN_E=400$ excitatory and $K_i=pN_I=100$ inhibitory
recurrent afferents. Every neuron also receives external excitatory and inhibitory events from independent Poisson processes of rates $K_e u_E(t)$ and $K_i u_I(t)$: the external drive is specified by the rates per source, $u_E$ and $u_I$, of two pools of the same sizes as the recurrent ones. One realisation of the connectivity is called a \emph{graph}; one realisation of the external input on a graph is a \emph{trial}. Simulations used Brian~2 \cite{stimberg2019brian} with forward Euler integration and a 0.1\un{ms} step.

\begin{table}[htbp!]
\centering
\small
\caption{Parameters of the nominal network. In the transfer experiment (Section~\ref{sec:transfer}) exactly one of $b_E$, $\tau_e$ or $\tau_i$ is changed.}
\label{tab:params}
\begin{tabular}{@{}llll@{}}
\toprule
Quantity & Value & Quantity & Value \\
\midrule
Capacitance $C_m$ & 200\un{pF} & Quantal conductances $Q_e$, $Q_i$ & 1.5\un{nS}, 5\un{nS} \\
Leak $g_L$, $E_L$ & 10\un{nS}, $-65$\un{mV} & Synaptic decays $\tau_e$, $\tau_i$ & 5\un{ms}, 5\un{ms} \\
Threshold $V_T$, reset $V_r$ & $-50$\un{mV}, $-65$\un{mV} & Reversal $E_e$, $E_i$ & 0\un{mV}, $-80$\un{mV} \\
Slope $\Delta_T$ (RS, FS) & 2\un{mV}, 0.5\un{mV} & Populations $N_E$, $N_I$ & 8{,}000, 2{,}000 \\
Refractory period & 5\un{ms} & Connection probability $p$ & 0.05 \\
Adaptation $b_E$, $\tau_w$, $a$ (RS) & 10\un{pA}, 500\un{ms}, 0 & Afferents $K_e$, $K_i$ & 400, 100 \\
\bottomrule
\end{tabular}
\end{table}

\subsection{Forecast task}
\label{sec:task}

Every run lasts 10\un{s}. During a 6\un{s} \emph{preparation} the drive is constant ($u_E=2.5$\un{Hz}, $u_I=0$); it is followed by a 4\un{s} \emph{future} with a prescribed drive history $(u_E(t),u_I(t))$. The preparation lets the network forget its arbitrary initial condition. We also used trajectories between its fifth and sixth seconds to track the shift of the state: the rates still changed by about 0.01\un{Hz} and the mean adaptation by 0.3\un{pA}. Time $t=0$ is the end of the preparation. The observable is $X_1(t)=(\nu_E,\nu_I,W)$ in bins of 5\un{ms}: $\nu_p$ is the spike count of population $p$ divided by $N_p$ and by the bin width, and $W$ is the adaptation current averaged over the excitatory neurons and over the bin. For one graph and one drive history, the \emph{reference} is the mean of $X_1$ over $n$ trials. We call such a graph-history pair a \emph{future}.

A model receives a \emph{past-only start}, being both the trial-mean rates over the last second of the preparation and the trial-mean adaptation at its end, and the complete drive history, which is known in advance as in a stimulation experiment. It then integrates for 4\un{s} without further observation of the network.  Drive histories were assembled from constant levels, steps, ramps, rectangular and Gaussian pulses, pulse trains, irregular piecewise-constant sequences, sinusoidal and multisine modulations, and joint changes of $u_E$ and $u_I$: a constant drive tests only the resting
level, whereas steps, pulses and oscillations test gain and timing. Each training graph received twelve histories: eight drawn at random for that graph, one from each of eight families, and four shared by all graphs. Models are tested on new graphs and on new waveforms. Table~\ref{tab:cohorts} details the different cohorts used in the study. We distinguish training data, used to fit model parameters, development data (also called the \textit{validation set} in machine-learning terminology), used to select hyperparameters and stopping points, and independent test data, used to evaluate the frozen models.

\subsection{Validation of prediction}

We wonder whether a good forecast of a model hide a response that is wrong at the network's state, for instance thanks to compensation. Indeed, if a model underestimates excitatory firing when given the network's observed state, and if it also underestimates inhibitory firing, its excitatory population receives too little inhibition. This raises the predicted excitatory rate and can bring it close to the observed value. The two errors partly cancel to give correct prediction, but for wrong reasons.

A \emph{closed-loop} forecast integrates the mean field autonomously, so the error of each population feeds back on the others. An \emph{open-loop response test} evaluates a model's response once, at the state the network itself reached, and compares the predicted rate with the observed one; nothing is fed back. Comparing the two reveals forecasts that are accurate because errors compensate.

\subsection{First-order mean field and the erfc transfer function}
\label{sec:mf1}

The first-order mean-field (MF1) describes the same three quantities by
\begin{equation}
T\,\dot\nu_E = \mathcal{F}_E(\nu_E+u_E,\ \nu_I+u_I,\ W)-\nu_E,\qquad
T\,\dot\nu_I = \mathcal{F}_I(\nu_E+u_E,\ \nu_I+u_I)-\nu_I,\qquad
\dot W = -\frac{W}{\tau_w}+b_E\,\nu_E,
\label{eq:mf1}
\end{equation}
with $T=5$\un{ms}. It is the first-order truncation of the master-equation formalism \cite{el2009master} with the adaptation equation of \cite{di2019biologically}. Each population responds to the per-source rates of its excitatory and inhibitory afferents, recurrent plus external. $\mathcal{F}_p$ is the TF of cell type $p$: the stationary rate of one neuron whose $K_e$ excitatory and $K_i$ inhibitory afferents fire as independent Poisson processes at the given rates $f_e$, $f_i$, and whose adaptation current is held at $W$ (adaptation neither decays nor jumps by counting spikes).

The semi-analytical TF \cite{zerlaut2016heterogeneous,zerlaut2018modeling} first treats the membrane as linear and non-spiking. With total input rates $\lambda_s=K_sf_s$ and mean conductances $\mu_{G_s}=Q_s\tau_s\lambda_s$, the total conductance is $G_0=g_L+\mu_{G_e}+\mu_{G_i}$, the effective membrane time constant $\tau_m=C_m/G_0$, and the mean, standard deviation and autocorrelation time of the voltage are
\begin{equation}
\mu_V=\frac{\mu_{G_e}E_e+\mu_{G_i}E_i+g_LE_L-W}{G_0},\qquad
\sigma_V^2=\sum_{s}\frac{\lambda_s\,(U_s\tau_s)^2}{2(\tau_s+\tau_m)},\qquad
\tau_V=\frac{\sum_s\lambda_s(U_s\tau_s)^2}{\sum_s\lambda_s(U_s\tau_s)^2/(\tau_s+\tau_m)},
\label{eq:moments}
\end{equation}
where $U_s=Q_s(E_s-\mu_V)/G_0$ sets the size of the voltage deflection caused by one event. Then, the rate is
\begin{equation}
\mathcal{F}=\frac{\alpha}{2\tau_V}\,\erfc\!\left(\frac{V^{\mathrm{eff}}_{\mathrm{thr}}-\mu_V}{\sqrt2\,\sigma_V}\right),
\qquad
V^{\mathrm{eff}}_{\mathrm{thr}}=\sum_{k=1}^{10}P_k\,m_k(\tilde\mu_V,\tilde\sigma_V,\tilde\tau_V),
\label{eq:erfc}
\end{equation}
where $m_k$ are the ten monomials of degree at most two in the normalised moments
$\tilde\mu_V=(\mu_V+60\un{mV})/10\un{mV}$, $\tilde\sigma_V=(\sigma_V-4\un{mV})/6\un{mV}$ and
$\tilde\tau_V=\tau_Vg_L/C_m-0.5$. The ten coefficients $P_k$ of each cell type absorb what the Gaussian, non-spiking picture misses. Detailed and pedagogical derivation of this system is presented in \cite{bossard2026mechanistic}. The prefactor $\alpha$, an extension proposed in \cite{carlu2020mean} for high rates, rescales the ceiling $\alpha/\tau_V$ of the rate. It is fitted once per model on isolated cells and kept at these values in the neural threshold and in every network refit.








\subsection{Score and uncertainty}
\label{sec:score}

For each graph and input history, let $x^{(j)}_{c,k}$ be the value of the channel $c\in\{E,I,W\}$ of the observed state $X_1=(\nu_E,\nu_I,W)$ in bin $k$ of SNN trial $j$. We compare one forecast $\hat x$ with the trial-mean reference $x_{c,k}=n^{-1}\sum_{j=1}^{n}x^{(j)}_{c,k}$ over the scoring window $[0.2,4)$\un{s}. The scaled loss is
\begin{equation}
L=\frac{1}{760}\sum_{k=40}^{799}\sum_{c\in\{E,I,W\}}
\left(\frac{\hat x_{c,k}-x_{c,k}}{\bar X_c}\right)^2,\qquad
\bar X=(4.69\un{Hz},\ 16.16\un{Hz},\ 23.47\un{pA}).
\label{eq:loss}
\end{equation}
The scales $\bar X_c$ are the resting levels of the three channels (means over the last second of the preparation, averaged over six training graphs) and were frozen before any evaluation. Scaling is needed to equivalent adding errors in Hz and in pA, and it keeps the inhibitory rate (around more than three times the excitatory one) from dominating. As a guide to the values below, $L=0.0005$ corresponds for example to a constant error of 0.105\un{Hz} in $\nu_E$ alone, or 0.36\un{Hz} in $\nu_I$ alone, or 0.52\un{pA} in $W$ alone. We exclude the first 0.2\un{s} to reduce the influence of the transition from the observed initial state to the autonomous forecast.

Even a forecast equal to the true trial mean has a positive expected loss when scored against the mean of $n$ independent trials. We estimate this \emph{sampling contribution} as
\begin{equation}
L_{\mathrm{samp}}
=\frac{1}{760}\sum_{k=40}^{799}\sum_{c\in\{E,I,W\}}
\frac{\operatorname{Var}_j(x^{(j)}_{c,k})}{n\,\bar X_c^2},
\end{equation}
where $\operatorname{Var}_j$ is the sample variance across trials for channel $c$ and bin $k$.

The graph is the unit of inference because trials and histories on the same graph share its connectivity. For model comparisons, we average paired loss differences over histories within each graph and estimate uncertainty across graphs. For two models, the loss difference is averaged over the histories of each graph, and the graph-level differences give a mean and a two-sided 90\,\% Student $t$ interval. Before the sealed evaluation we fixed a practical margin $m=0.0005$ and a sensitivity value of 0.00025. An interval inside $(-m,m)$ is read as practical equivalence, an interval wholly below $-m$ as a gain beyond the margin. Figure~\ref{fig:inputlaw} uses a different measurement on purpose: the root-mean-square error (RMSE) of each channel over all 800 bins of one future, in physical units.

For the sealed test on 24 new graphs, we fixed the models, selection rules, comparisons and practical margins before simulating the test networks. The earlier assessments also used frozen models on new graphs, and their results were available when later analyses were designed. We subsequently reused existing simulations to evaluate the forecast under continuation of the three network-recurrent input statistics informed models (C, G, and J) in Figs.~\ref{fig:inputlaw} and~\ref{fig:transfer}.

\subsection{Models}
\label{sec:models}

All models forecast the same three population variables $(\nu_E,\nu_I,W)$ from the same observed initial state and known external drive. They differ in what they are fitted to and which parts of the mean field they retain. Table~\ref{tab:models} summarises the comparisons.

\begin{table}[hbtp!]
\centering
\footnotesize
\caption{Models compared. All forecast $(\nu_E,\nu_I,W)$ from the same past-only start and known drive. "Classical moments" are those of Eq.~\eqref{eq:moments}; they contain $b_E$ only through $W$ and the synaptic time constants explicitly.}
\label{tab:models}
\begin{tabularx}{\textwidth}{@{}>{\raggedright\arraybackslash}p{2.4cm}>{\raggedright\arraybackslash}p{3.8cm}>{\raggedright\arraybackslash}p{5.1cm}L@{}}
\toprule
Model & Fit target & What is fitted & Read at forecast time \\
\midrule
Cellular quadratic & isolated cells, independent Poisson input & 10 threshold coefficients and $\alpha$ per cell type & classical moments \\
\thnn{} (neural threshold) & same cells & MLP threshold, 81 parameters per cell type & classical moments \\
\ratenn{} (neural rate) & same cells & MLP rate, 161 (RS) and 129 (FS) parameters & per-source rates and $W$ \\
TVBSim pair & not fitted here & imported threshold coefficients & classical moments \\
\addlinespace
C & controlled cells; arrival statistics of training networks & threshold with three input-law terms; statistics map & classical moments and two input statistics from the state \\
G & same & threshold and $\alpha$ on generalised moments; statistics map & generalised moments from the state \\
J & same kinds of data, at five adaptation strengths & threshold on renewal-corrected moments; statistics, renewal and dispersion laws & corrected moments, averaged over the distribution of inputs \\
\addlinespace
\thone & trajectories of 24 graphs & 20 bounded threshold corrections & classical moments \\
\thone{} + origin offset & nothing further & none & as \thone, plus the observed start level \\
MF1-MLP-TF & same trajectories & two MLP TFs, 146 parameters & per-source rates and $W$; exact adaptation equation \\
X1-MLP & same trajectories & three-variable field, 357 parameters & state and external drive; no physiological parameter \\
\bottomrule
\end{tabularx}
\end{table}

\paragraph{Transfer functions fitted to isolated cells:} 

We fitted three TF to firing rates measured under independent Poisson input. The \emph{cellular quadratic} fits the effective threshold in Eq.~\eqref{eq:erfc} as a quadratic polynomial of
the voltage moments. The \emph{neural threshold} (\thnn{}) replaces that polynomial with a MLP and retains the voltage moments, the erfc form. The \emph{neural rate} (\ratenn{}) uses its MLP to predict the firing rate directly from the input rates and, for RS cells, the held adaptation.

All three models used the same 1,422 training conditions and 735 development conditions. Each condition gives a mean firing rate measured over 10\un{s} across 128 cells. The squared rate error gives equal total weight to each of three groups of conditions: those near the network's operating points, those spanning its operating range, and those in an outer guard region. A final set of 100 RS and 40 FS was chosen from the input coordinates alone and simulated after the fits were frozen.

Each neural model uses a single hidden layer,
\begin{equation}
g_\vartheta(z)=c+v^{\top}\tanh(Az+a).
\label{eq:mlp}
\end{equation}
The neural threshold takes the normalised voltage moments $(\tilde\mu_V,\tilde\sigma_V,\tilde\tau_V)$ as input and uses 16 hidden units (81 parameters per cell type). The neural rate uses $\mathcal{F}=\softplus(g_\vartheta(z))\,(1\un{Hz})$, with 32 hidden units and standardised inputs $(f_e,f_i,W)$ for RS cells (161 parameters) or $(f_e,f_i)$ for FS cells (129 parameters). Widths, ridge penalties and random starts were selected on the development conditions. The fits used trust-region least squares with analytic Jacobians \cite{virtanen2020scipy}.

We also include the \emph{TVBSim pair}, the excitatory and inhibitory threshold coefficients from our recent laboratory's whole-brain simulation code. This pair serves as a reference from whole-brain modelling, and was not refitted for this specific study. The TVB-AdEx framework is described by Sacha et al.~\cite{sacha2025computational}.

\paragraph{Models fitted to network trajectories:}

We fitted three models to the same 288 training futures (12 input histories on each of 24 graphs). \thone{} refits the effective threshold, \emph{MF1-MLP-TF} learns both transfer functions within MF1, and \emph{X1-MLP} learns all three population equations.

For \thone{}, we retain the MF1 equations, the erfc form. We fit a vector $\Delta\mathbf P$ of corrections to the cellular threshold coefficients $\mathbf P^{\mathrm{cell}}$, ten per cell type, with each correction bounded by $\pm2$\un{mV}. The objective gives equal weight to all training graphs:
\begin{equation}
\mathcal L(\Delta\mathbf P)=
\frac{1}{G}\sum_{g=1}^{G}\frac{1}{H_g}\sum_{h=1}^{H_g}
L_{g,h}(\Delta\mathbf P),
\label{eq:training_objective_loss}
\end{equation}
where $H_g$ is the number of input histories on graph $g$ and
$L_{g,h}$ is the loss of the forecast made with coefficients
$\mathbf P^{\mathrm{cell}}+\Delta\mathbf P$. During fitting, each missing bin and channel of a stopped forecast is assigned a scaled residual of 10 before squaring.

\emph{MF1-MLP-TF} retains Eq.~\eqref{eq:mf1}, including the adaptation equation with its parameter $b_E$. It replaces the excitatory and inhibitory TFs with $\mathcal{F}_p=\varsigma_p\,\softplus(g_p(z_p))$, using fixed output scales $\varsigma_p$ and 16 hidden units per TF (146 parameters in total). The inputs are the standardised $(\nu_E+u_E,\nu_I+u_I,W)$ for the excitatory population and $(\nu_E+u_E,\nu_I+u_I)$ for the inhibitory population.

\emph{X1-MLP} predicts the three state derivatives directly,
\begin{equation}
\dot x_c=\frac{\varsigma_c}{\tau_c}\big[g_c(z)+(Mz)_c+m_c\big],
\qquad c\in\{E,I,W\}.
\label{eq:x1mlp}
\end{equation}
Its input $z$ is the standardized vector $(\nu_E,\nu_I,W,u_E,u_I)$. Each head $g_c$ has 16 hidden units, $Mz+m$ is an affine shortcut, and $\tau=(5\un{ms},5\un{ms},0.5\un{s})$ contains fixed output time scales (357 parameters in total). The field is Markovian in $X_1$ and takes the current population state and external drive as inputs.

Both neural models were fitted with exact forward sensitivities and a Levenberg--Marquardt solver, using forecast horizons that grew from 0.3 to 4\un{s}. A development cohort was used to select the hyperparameters, training conditions and stopping points (Appendix~\ref{app:learners}).

\paragraph{Control for the resting level:}
The \emph{origin offset} is applied to \thone{} without further training. We run \thone{} for 4\un{s} from the observed start $x_0$ under the preparation drive and compute its late level $\ell$ over $[3,4)$\un{s}. We add the constant $x_0-\ell$, one value per graph and channel, to every \thone{} forecast on that graph. The origin offset aligns the model's predicted resting level with the observed SNN starting level while preserving the shape of the forecast. Using the same observed start as the other models, this control tests how much of the learned field's improvement can be recovered by shifting the resting level alone.

\paragraph{Transfer functions informed by input-law:}
At fixed mean input current, the firing rate of an integrate-and-fire neuron can depend on the strength and timescale of auto- and cross-correlations in its presynaptic spike trains \cite{moreno2008theory}. The models C, G and J use synaptic arrival statistics measured in network simulations and are fitted to firing rates from controlled single-cell simulations. They never see network trajectories. C uses those statistics to correct the effective threshold. G uses them to recompute the voltage variance $\sigma_V$ and correlation time $\tau_V$. J also models the regularity of inhibitory arrivals and averages the cell response over the different inputs received by neurons in a population. Section~\ref{sec:inputlaw} motivates these models, and Appendix~\ref{app:derivations} gives their derivations.

\subsection{Calibration support and forecast validity}
\label{sec:support}

The \emph{calibration support} is the range covered by the data used to fit a response. A \emph{strict} forecast stops when an evaluation leaves this range. For C, G and J, the main comparisons use \emph{continuation}, which allows extrapolation beyond the calibration support and records where it occurs. Forecasts stop if the response becomes undefined or the state is inadmissible (a negative or non-finite rate or moments). The network-fitted neural models enforce bounds on firing rates and adaptation ($[0,200]$\un{Hz}, corresponding to the refractory period of 5\un{ms}). 
A forecast stops for inadmissible state; nothing is clipped, and we score only forecasts that complete the full scoring window.

We integrated the mean fields with fourth-order Runge--Kutta using steps of 0.125\un{ms} or 0.5\un{ms} when halving the step was negligible.

\subsection{Pulse transmission between coupled mean fields}
\label{sec:gridmethods}

Mean fields of this family serve as the nodes of whole-brain models, in which the excitatory rate of one node enters the input of the nodes it projects to \cite{sanz2013virtual,goldman2023comprehensive,sacha2025computational}. Every test above concerns one isolated network. We therefore asked what the models predict once they are coupled: how much of the response evoked in one node reaches nodes one and two links away, and whether the response of an isolated node anticipates it.

\begin{figure}[hbtp!]
\centering
\includegraphics[width=0.85\textwidth]{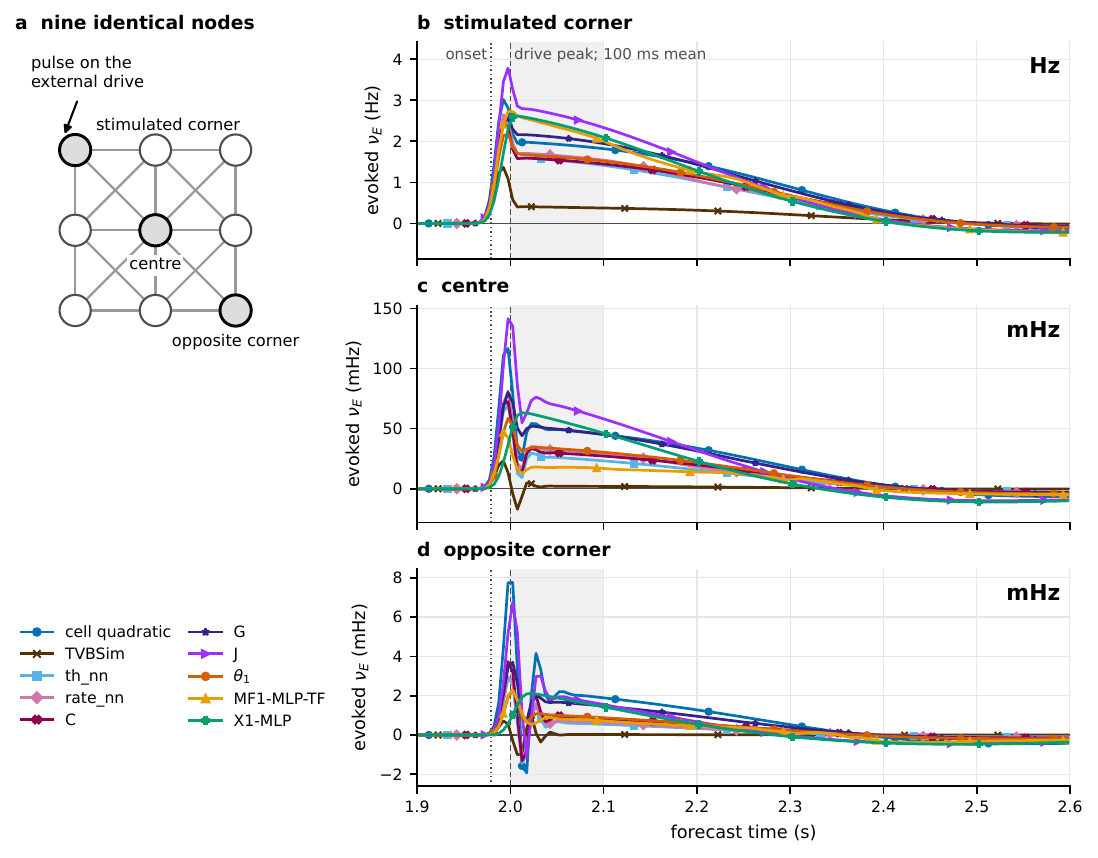}
\caption{\textbf{A pulse transmitted between coupled mean fields.} (a)~Nine copies of one frozen model at nominal physiology on an open $3\times3$ grid. Every link is reciprocal: each node adds the excitatory rate of each of its neighbours, delayed by 5\un{ms} and multiplied by $K_{\mathrm{link}}/400$ with $K_{\mathrm{link}}=16$, to its external excitatory drive (Eq.~\eqref{eq:grid}). A corner, an edge and the centre node have 3, 5 and 8 neighbours. Time is counted from the end of a 6\un{s} preparation of the coupled grid, and a Gaussian pulse of external excitatory drive ($+5$\un{Hz} at its peak, rise and decay widths of 10 and 200\un{ms}) is applied to one corner. (b-d)~Evoked excitatory rate, the pulse run minus the matched no-pulse run started from the same prepared state, in 5\un{ms} bins, for ten models: (b)~stimulated corner, in Hz; (c)~centre, one link away, and (d)~opposite corner, two links away, both in mHz. Dotted line: onset of the pulse (1.979\un{s}, where the drive first reaches 10\,\% of its peak increment). Dashed line: peak of the drive (2.000\un{s}). We use two readouts. The \emph{peak} is the highest 5\un{ms} bin of the evoked rate in $[1.8,2.7)$\un{s}. The \emph{100\un{ms} mean} is the signed mean over the shaded window $[2.0,2.1)$\un{s}, which begins at the drive peak. The MF1-MLP-TF curve is the average of the waveforms of its three seeds, each simulated on its own grid, taken before any readout. No spiking network was simulated on the grid.}
\label{fig:grid_propagation}
\end{figure}

Nine copies of one frozen model, at nominal physiology, were placed on an open $3\times3$ grid with reciprocal links between immediate and diagonal neighbours (Fig.~\ref{fig:grid_propagation}a). Each neighbour contributes its excitatory rate, delayed by 5\un{ms} and multiplied by $K_{\mathrm{link}}/400$, to the external excitatory drive of the receiving node $i$:
\begin{equation}
u_{E,i}(t)=2.5\un{Hz}+s_i(t)+\frac{K_{\mathrm{link}}}{400}\sum_{j\in\mathcal{N}(i)}\nu_{E,j}(t-5\un{ms}),
\qquad u_{I,i}=0,
\label{eq:grid}
\end{equation}
where $\mathcal{N}(i)$ is the set of one link neighbours of node $i$ and $s_i$ is a Gaussian pulse of excitatory drive ($+5$\un{Hz} at its peak), applied to one corner and zero elsewhere. $K_{\mathrm{link}}$ is the number of excitatory afferents that a neuron receives from each neighbouring node. The denominator is the size $K_e=400$ of the external pool, because $u_E$ is a rate per external source. We ran the ten models of Table~\ref{tab:models} (all but the origin offset) for $K_{\mathrm{link}}$ from 0 (equivalent to isolated nodes) to 32, and report $K_{\mathrm{link}}=16$ unless stated otherwise.

Each pulse run was paired with a no-pulse run started from the same prepared state of the grid, and the \emph{evoked rate} at a site is the excitatory rate of the pulse run subtracted by the no-pulse run at the same time. We read it at the stimulated corner (the source), at the centre (one link away), and at the opposite corner (two links away). The \emph{isolated-node estimate} predicts the first link from a single uncoupled node. The gain of an isolated node ($K_{\mathrm{link}}=0$) is the peak of its evoked rate divided by the peak of the pulse, and a link scales the evoked rate of the source by $K_{\mathrm{link}}/400$ in the drive of the receiver. The estimated ratio of the centre peak to the source peak is therefore $(K_{\mathrm{link}}/400)$ times this gain. It keeps the direct link alone and ignores the seven other neighbours of the centre and all feedback. In a \emph{common-source} control, every link leaving the stimulated corner carried the same waveform, the response of an isolated cellular quadratic node, whichever model occupied the grid; the corner itself and the eight other nodes evolved freely. No spiking network was simulated on the grid, so this substudy compares the predictions of the models with one another.

\section{Results}

\subsection{A more accurate cellular transfer function does not give a more accurate network forecast}
\label{sec:cells}

\begin{figure}[hbtp!]
\centering
\includegraphics[width=\textwidth]{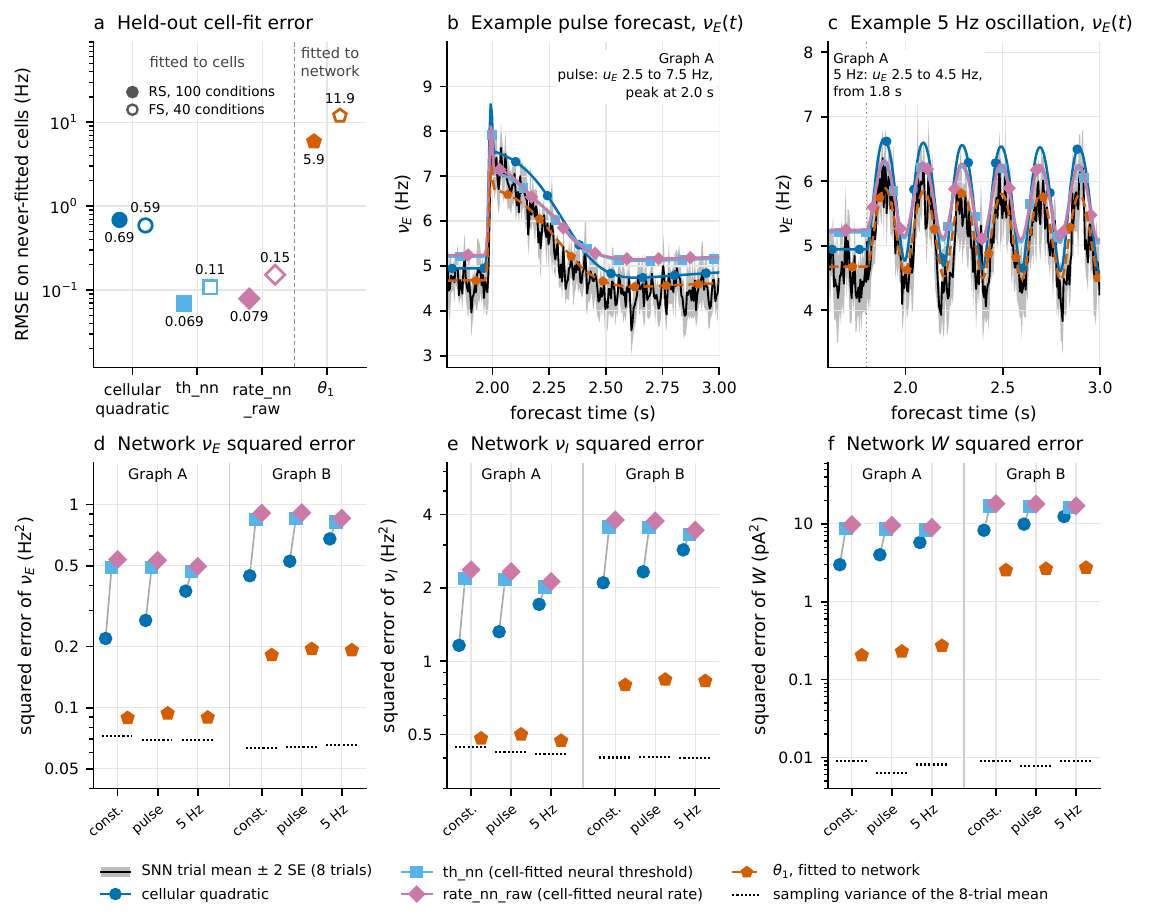}
\caption{\textbf{A more accurate cellular fit does not give a more accurate network forecast.} (a)~Weighted RMSE of each TF on 140 held-out isolated-cell conditions (filled markers: 100 RS conditions; open hollow markers: 40 FS conditions; logarithmic axis). The cellular quadratic, \thnn{} and \ratenn{} were fitted to the same isolated cells; \thone{} is the same quadratic erfc form refitted to network trajectories (Section~\ref{sec:netfits}), evaluated here on the same cells. (b,\,c)~Excitatory rate on graph~A: network mean of eight trials (band: $\pm2$ standard errors) and MF1 forecasts with each of the four frozen TFs, for a Gaussian pulse of excitatory drive~(b) and a 5\un{Hz} oscillation~(c); the dotted vertical line marks the pulse peak or the oscillation onset. (d-f)~Squared error of each forecast with respect to the network trial mean over $[0.2,4)$\un{s}, for $\nu_E$ and $\nu_I$ (Hz$^2$) and $W$ (pA$^2$), for the three drive histories on each of two graphs (A and B, not averaged). Grey lines join the three cell-fitted TFs of one case, \thone{} is drawn beside them, and dotted ticks give the sampling variance of the eight-trial mean. All forecasts share the MF1 equations, starts and drives; neither graph was used to fit \thone.}
\label{fig:cells}
\end{figure}

The cellular quadratic leaves systematic errors on isolated cells. On the 140 held-out conditions its weighted RMSE is 0.69\un{Hz} for RS and 0.59\un{Hz} for FS cells, and its typical residual is three to four times the sampling standard error of the measured rates (Fig.~\ref{fig:cells}a). Both neural TFs remove this error: the neural threshold reaches 0.07\un{Hz} (RS) and 0.11\un{Hz} (FS), the neural rate 0.08 and 0.15\un{Hz}, with residuals of about one standard error. On isolated cells they are as accurate as the data can tell.

We then placed each of the three frozen functions in MF1, changing nothing else (same equations, starts, drives and score), and forecast two graphs under three drive histories: a constant drive, a Gaussian pulse and a 5\un{Hz} oscillation, eight trials each. Surprisingly, the ordering reversed. In all tested graph-history cases, and for each of $\nu_E$, $\nu_I$ and $W$, both neural TFs gave a larger squared error than the cellular quadratic, with paired 95\,\% intervals over trials well above zero (Fig.~\ref{fig:cells}d-f). Under constant drive on the first graph, for instance, the squared error on $\nu_E$ was 0.22\un{Hz^2} for the quadratic, 0.49\un{Hz^2} for the neural threshold and 0.54\un{Hz^2} for the neural rate, against a sampling variance of the eight-trial reference of 0.07\un{Hz^2}. At rest all three forecasts sit above the network (Fig.~\ref{fig:cells}b,c), and the more faithful cell models sit higher.

Because only the cellular TF was varied, this shows that accuracy on independent Poisson input is not what limits the forecast. It also suggests where the network accuracy of the quadratic comes from: its cell-level error offsets part of an error made elsewhere in the reduction. The network-fitted threshold \thone{} (Section~\ref{sec:netfits}) makes the same point from the other side. On this panel, whose graphs are disjoint from its training graphs, \thone{} has a lower error than the cellular quadratic in all 18 graph-history-channel entries. Yet as a description of the isolated neuron it is poor: its held-out cell error is 5.9\un{Hz} (RS) and 11.9\un{Hz} (FS), about 9 and 20 times that of the quadratic it started from, although its threshold differs from the quadratic's by only about 1\un{mV}. This emphasizes the fact that the firing rate is very sensitive to the threshold. We stress that the cellular quadratic and \thone{} thus answer different questions with one functional form, as the first describes the cell under independent input, the second is a \emph{network-effective} threshold, and neither should be read as the other. Overall, this highlights discrepancies between the forecast of single cells activity, and the forecast of the activity of these cells within an homogeneous network.

\subsection{What does a neuron receive inside the network? Can a transfer function account for it?}
\label{sec:inputlaw}

\paragraph{Recurrent input is not independent Poisson input:} We wondered why would a better cell model forecast worse? The TF experiment drives a neuron with independent Poisson trains only. To see what a neuron receives in the network, we recorded the arrival times of recurrent excitatory and inhibitory events at 128 excitatory and 128 inhibitory target neurons in 32 stationary runs on two graphs. Counts of recurrent excitatory arrivals in 25\un{ms} windows had a Fano factor $(F_f)$ of 1.22 (range across runs 0.99-1.63) and counts of inhibitory arrivals 0.78 (0.61-1.04), where a true Poisson process gives~1. Additionally, excitatory and inhibitory arrivals were positively correlated, inhibition lagging excitation by about 0.6\un{ms}, with an excess coincidence rate of about a quarter of the smaller of the two recurrent rates. Recurrent excitation is thus burstier than Poisson, recurrent inhibition more regular, and the two arrive together more often than by chance, as expected when inhibition tracks excitation \cite{renart2010asynchronous} and as known to change neuronal gain \cite{salinas2000impact,salinas2001correlated}.

To test whether this matters at fixed mean input, we replayed arrivals into isolated copies of network neurons. Each copy received either the exact events recorded at its original in the network or fresh independent Poisson trains with that neuron's own mean excitatory and inhibitory arrival rates. In both cases its adaptation current was held at the population mean, as in a TF measurement. On one graph, 64 RS cells fired at 4.78\un{Hz} under the recorded arrivals and at 6.67\un{Hz} under mean-matched Poisson input, a difference of $-1.89$\un{Hz} (95\,\% interval over four paired realisations $[-2.49,-1.29]$); on a second graph the rates were 4.74 and 6.51\un{Hz} ($-1.77$\un{Hz}, $[-2.24,-1.30]$). FS cells lost 2.2 to 2.8\un{Hz}. Therefore, an isolated-cell TF, however accurate, is evaluated on the wrong kind of input: at the network's operating point it overestimates the excitatory rate by over a third.

\paragraph{An input law and its descriptors:} We summarised the measured structure by a minimal input law for a target neuron. External arrivals remain independent Poisson processes. Recurrent arrivals, of total rates $\lambda^{\rec}_e=K_e\nu_E$ and $\lambda^{\rec}_i=K_i\nu_I$, are composed of (i)~excitatory-inhibitory pairs at rate $c$, an excitatory event followed after a delay $\delta$ by an inhibitory one; (ii)~unpaired inhibitory events, Poisson at rate $\lambda^{\rec}_i-c$; and (iii)~unpaired excitatory events whose rate $r_e[1+a_eZ(t)]$, with $r_e=\lambda^{\rec}_e-c$, is modulated by a random telegraph signal $Z=\pm1$ of correlation time $\tau_c$. Mean rates are unchanged, and a paired fraction $\rho=c/\min(\lambda^{\rec}_e,\lambda^{\rec}_i)=0$ with $a_e=0$ recovers independent Poisson input exactly. The laws were chosen according to the arrival statistics alone, and never on firing trajectories. We used eight constant-drive inputs across two graphs to compare how well candidate input laws reproduced the contributions of recurrent arrival correlations to voltage variance, fitting on one graph and testing on the other in turn. For C and G, $\delta=0.7$\un{ms} for excitatory and 0.6\un{ms} for inhibitory targets and $\tau_c\approx2.2$\un{ms}.

During a forecast no arrival is observed. The two descriptors of the law are read from the model's own evolving state by a \emph{statistics map}, separately for excitatory and inhibitory targets: $\rho=\varphi(Q(z))$ and $a_e=0.95\,\varphi(\ell(z))$, with $\varphi$ the logistic function, $Q$ a quadratic and $\ell$ a linear polynomial of the standardised $(\nu_E,\nu_I,q)$, where $q=\nu_E/(\nu_E+u_E)$ is the recurrent share of excitation. For C and G, we fitted the map to estimates of $\rho$ and $a_e$ from recurrent arrivals on two training graphs at $b_E=10$\un{pA}. For each of eight constant drives, we estimated the descriptors separately from the last four seconds of each of two trials per graph. For the evoked data, we used four excitatory drive histories (two Gaussian pulses and oscillations at 3 and 5\un{Hz}). We estimated the descriptors in 50\un{ms} windows across eight trials for each graph and history. Therefore, at every step of a forecast the chain is first we feed the state and known drive, then the map estimates input law, which is feed to the TF of each population, and then goes to MF1. Nothing measured on the forecast network enters beyond the past-only start.

\paragraph{C and G models:} Model G keeps the erfc and the quadratic threshold and generalises the voltage moments to the input-law, beyond simple Poisson approximation. With $k_s(t)=(e^{-t/\tau_s}-e^{-t/\tau_m})/(\tau_s-\tau_m)$ the unit-area response of the membrane to one presynaptic event, the moments become:
\begin{equation}
\sigma_V^2=\sum_s\frac{\lambda_s(U_s\tau_s)^2}{2(\tau_s+\tau_m)}
+2\,U_e\tau_e\,U_i\tau_i\;c\,P(\delta)
+(U_e\tau_e)^2\,r_e^2a_e^2\,K_{ee},
\qquad \tau_V=\frac{S_V(0)}{2\sigma_V^2},
\label{eq:G}
\end{equation}
where $P(\delta)$ is the overlap integral of the two voltage responses of a pair, $K_{ee}\in(0,1)$ measures how much of the modulation survives the membrane filter, and $S_V(0)$ is the zero-frequency spectrum of the voltage (derivation of the expressions in Appendix~\ref{app:derivations}); $\mu_V$ is unchanged. Since $U_eU_i<0$, pairing lowers the voltage variance, because each inhibitory partner cancels part of its excitatory event, and the slow modulation raises it. Model C keeps the classical moments of Eq~\eqref{eq:moments} and only adds to the threshold three correction terms that vanish for independent input,
\begin{equation}
V^{C}_{\mathrm{thr}}=\sum_{k=1}^{10}P_k\,m_k(\tilde\mu,\tilde\sigma,\tilde\tau)
+\gamma_1\kappa+\gamma_2\kappa\tilde\mu+\gamma_3\epsilon_e,
\qquad
\kappa=\frac{c}{\sqrt{\lambda_e\lambda_i}},\quad
\epsilon_e=\frac{2\tau_c\,r_e^2a_e^2}{\lambda_e},
\label{eq:C}
\end{equation}
where $\kappa$ is the normalized pairing coefficient between excitatory and inhibitory arrival counts and $1+\epsilon_e$ the Fano factor of excitatory counts in long windows. Both use the total rates $\lambda_s=K_s(\nu_s+u_s)$, so independent external input dilutes them and falls back to the original threshold. The coefficients of both models (thresholds, $\alpha$ and $\gamma$) were fitted to the firing rates of isolated cells with held adaptation, driven by synthetic arrivals that follow the law, at operating points visited by training networks. No population rate trajectories of a network enters either fit. 

At the resting state ($\nu_E=4.8$\un{Hz}, $\nu_I=16.2$\un{Hz}, $W=24$\un{pA}) the law lowers $\sigma_V$ of an RS cell from 3.78 to 3.56\un{mV} in G and raises its threshold by 0.34\un{mV} in C; the predicted rate falls from 5.7 to 4.6\un{Hz} (C) and from 5.6 to 4.4\un{Hz} (G).
On two new graphs simulated after freezing, with all strict forecasts complete, the late bias of $\nu_E$ under constant drive fell from $+0.38$ and $+0.64$\un{Hz} (neural threshold) to $-0.04$ and $+0.22$\un{Hz} (C) and $-0.07$ and $+0.19$\un{Hz} (G), and the amplitude of the response to a 5\un{Hz} modulation rose from 0.73 and 0.79 of the network's to 0.87 and 0.95 (C) and 0.94 and 1.02 (G). The remaining error is visible in open loop (Fig.~\ref{fig:transfer}c). At the network's own late state on the new graphs, the excitatory response of the neural threshold exceeds the observed rate by 0.4\un{Hz}, whereas C falls short by 0.5\un{Hz} and G by 0.75\un{Hz}, and by 1.3 to 2.5\un{Hz} for the inhibitory population. C and G over-correct each population, and part of their closed-loop accuracy comes from the errors of the two populations offsetting each other.

\begin{figure}[hbtp!]
\centering
\begin{minipage}[c]{0.46\textwidth}
\includegraphics[width=\linewidth]{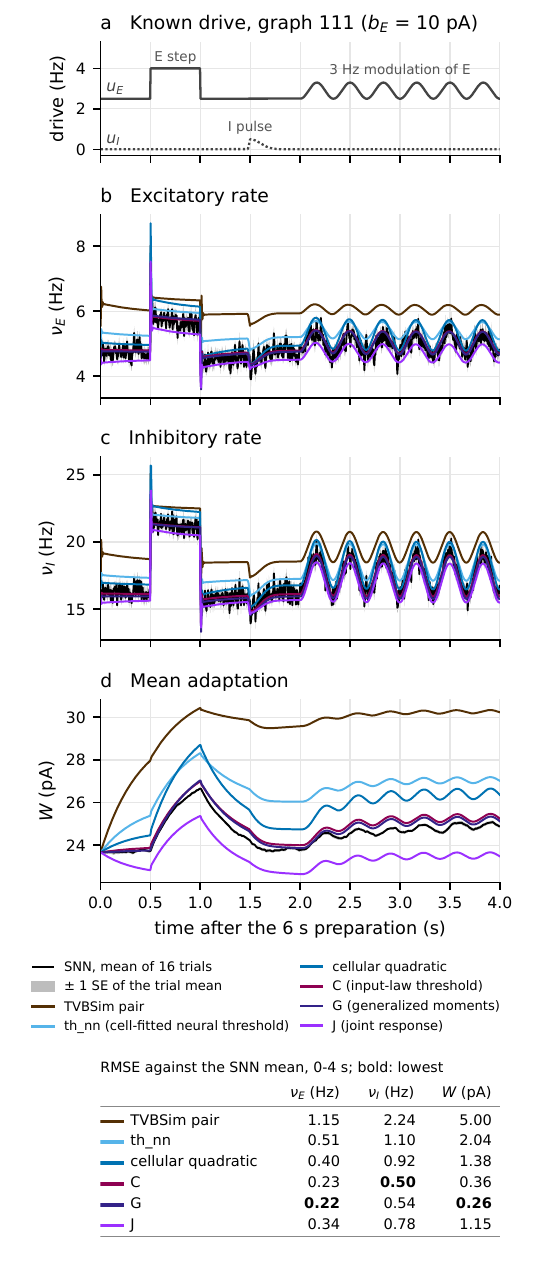}
\end{minipage}\hfill
\begin{minipage}[c]{0.5\textwidth}
\caption{\textbf{Six cell-level transfer functions on one evoked probe at nominal physiology.} (a)~Known drive on one graph of the sealed cohort: an excitatory step and return (0.5-1\un{s}), an inhibitory Gaussian pulse (1.5\un{s}) and a 3\un{Hz} modulation of the excitatory drive (from 2\un{s}). (b-d)~Excitatory rate, inhibitory rate and mean adaptation: network mean of 16 trials (black; band $\pm1$ standard error) and autonomous 4\un{s} MF1 forecasts from the same past-only start with six TFs, none fitted to network trajectories: three whose voltage moments assume independent Poisson input (TVBSim pair, \thnn, cellular quadratic) and three that read the input law (C, G, J). The curves of C, G and J are continued through support exits and are extrapolations after an exit (C and G leave their support for a few milliseconds from the onset of the step, and J is outside its calibrated moments throughout). Inset table: RMSE against the network mean over all 800 bins (0-4\un{s}) in the unit of each channel; bold marks the lowest value of a column. A forecast
equal to the true population mean would still score about the root-mean-square standard error of the 16-trial mean: 0.20\un{Hz} ($\nu_E$), 0.47\un{Hz} ($\nu_I$) and 0.07\un{pA} ($W$).}
\label{fig:inputlaw}
\end{minipage}
\end{figure}

\paragraph{A joint response: J model:} 

C and G capture excitatory modulation and excitatory-inhibitory pairing, but leave two measured properties of recurrent input unaccounted for. Inhibitory arrivals are more regular than Poisson arrivals, and neurons within a population receive different mean inputs (within-population heterogeneity). Model J extends the generalized-moment approach of G to account for both effects (Appendix~\ref{app:derivations}).

In the network, inhibitory counts showed more regularity than Poisson and had a mean Fano factor of 0.78 in 25\un{ms} windows. To reproduce this reduced variability, we represent unpaired recurrent inhibition as the superposition of independent renewal streams, reflecting the contribution of multiple presynaptic neurons. Within each stream, every arrival is followed by a fixed silent period $d$ and a newly drawn gamma-distributed waiting time $Y$, giving successive intervals $D=d+Y$ \cite{gerstner2014neuronal}. Different streams can produce closely spaced arrivals, while the regularity of each stream reduces the variability of their combined count. At rest, the fitted streams fire at approximately 25\un{Hz}, with a mean interval of 40\un{ms}, including a minimum interval $d=7.8$\un{ms}. This regularity reduces slow fluctuations in inhibitory input without changing its mean rate $r_i=\lambda_i^{\rec}-c$. We describe its effect through the fluctuation spectrum $r_i\Phi(\omega)$, where $\Phi(\omega)$ measures the power relative to Poisson input at each frequency. For the fitted renewal law, $\Phi(0)=\mathrm{CV}_D^2<1$ and $\Phi(\omega)$ approaches one at high frequencies. Accounting for the filtering of these fluctuations by the synapse and membrane gives the following correction to the voltage variance
of Eq.~\eqref{eq:G},
\begin{equation}
\Delta\sigma_V^2=-(1-\chi)\,
\frac{r_i(U_i\tau_i)^2}{2(\tau_i+\tau_m)},\qquad
\chi=2(\tau_i+\tau_m)\int_{-\infty}^{\infty}
\frac{\Phi(\omega)}
{(1+\omega^2\tau_i^2)(1+\omega^2\tau_m^2)}
\,\frac{d\omega}{2\pi}.
\label{eq:Jvar}
\end{equation}
Here $\chi$ is the fraction of the Poisson voltage variance retained by unpaired recurrent inhibition. At rest, $\chi=0.73$, so accounting for inhibitory regularity reduces this contribution by 27\,\%. J also corrects the mean voltage for the covariance between conductance and voltage fluctuations.

Even within a homogeneous population, neurons receive different numbers of synapses from presynaptic neurons firing at different rates. Because the transfer function is nonlinear, the response to the mean input can differ substantially from the mean response of the population \cite{roxin2011distribution}. J therefore approximates the distribution of recurrent arrival rates across neurons and averages the corresponding cell responses,
\begin{equation}
F^{J}_X=\sum_{j=1}^{81}w_j\,
F^{\mathrm{cell}}_X(L_{e,j},L_{i,j},W_j),\qquad
L_s\sim\mathcal N\!\big(K_s\nu_s,\,
K_s(1-p)\nu_s^2(1+\mathrm{CV}_s^2)\big).
\label{eq:Javg}
\end{equation}
Here $\mathrm{CV}_s$ describes the dispersion of firing rates across presynaptic neurons. The average is evaluated over a $9\times9$ Gauss--Hermite grid of excitatory and inhibitory inputs, with excitatory adaptation proportional to each node's firing rate and constrained to average to $W$.

The effect of this averaging revealed to be substantial. At the observed resting states of the network at nominal physiology, evaluating J's excitatory transfer function at the mean input and adaptation gave 2.78\un{Hz}. Averaging over the heterogeneous population raised the prediction to 4.31\un{Hz}, much closer to the observed 4.69\un{Hz}. We calibrated J's input statistics, inhibitory regularity and presynaptic rate dispersion on training networks spanning five adaptation strengths ($b_E=0$ to 100\un{pA}). As for G, the ten threshold coefficients per cell type were fitted to isolated neurons driven by synthetic arrivals following the corresponding input law.

\paragraph{Illustrative forecast:} 
Figure~\ref{fig:inputlaw} shows the six cell-level TFs on one illustrative graph of the sealed cohort under the evoked probe at nominal physiology. The three TFs with independent-Poisson moments run above the network almost throughout (mean offsets of $\nu_E$ of $+0.30$\un{Hz} for the cellular quadratic, $+0.45$\un{Hz} for the neural threshold and $+1.11$\un{Hz} for the TVBSim pair) and overshoot the onset of the step (8.0 to 8.7\un{Hz} in its first 100\un{ms}, against 6.4\un{Hz}). C and G follow the network in all three channels with their RMSEs over the 4\un{s} (0.23 and 0.22\un{Hz} for $\nu_E$, 0.50 and 0.54\un{Hz} for $\nu_I$) close to the standard error of the 16-trial reference itself (0.20 and 0.47\un{Hz}), so this future hardly separates them on the rates. J has the right shape at a lower level: its response to the 3\un{Hz} modulation has 0.91 of the network's amplitude and, with the mean offset removed, its rate RMSEs (0.22 and 0.51\un{Hz}) match those of C and G while that of $W$ stays twice theirs (0.27 against 0.14\un{pA}); it runs 0.26\un{Hz} below the network on $\nu_E$. This is one illustrative future on one graph, with RMSEs over the full four seconds. The cohort-level losses are in Table~\ref{tab:nominal} and Section~\ref{sec:transfer}.

J was exploratory and did not meet all the criteria fixed for it in advance. While being theoretically broader than model G because its formalism incorporate the one of G plus additional network-informed effects on top of it, it actually performs similar or worst in most of the tested cases. More importantly, its detailed description of the network input-law comes at an important computational cost (Appendix~\ref{app:cost}), and whether the additional details justify its computational cost in large networks of coupled mean fields remains an open question. A general network-aware TF therefore remains an open problem.

\paragraph{Opposing effects can hide a cell-response error:}
\label{sec:compensation}
We stress that a good forecast can hide compensation errors. Without adaptation, the neural threshold came close to the network's late excitatory rate, even though it predicted too much firing in isolated cells driven by network-like input. We probed this discrepancy by switching individual mechanisms on and off in a separate joint-response model J. At the observed network state, averaging over the different inputs received by neurons raised the predicted rate: the most strongly driven neurons contributed disproportionately to the average. Pairing excitatory and inhibitory arrivals and accounting for regular inhibition lowered the rate by almost as much. Both effects were several hertz, yet their sum was small. Therefore, both effects have substantial impact in network behavior, and neural threshold captured neither effect, yet benefited from their cancellation.

C and G capture some of the measured spike timing while still evaluating the response at a single representative input. Without adaptation, their timing correction lowered the predicted excitatory rate, and without the balancing increase from averaging over neurons, their forecasts fell further below the network on both new graphs tested. At nominal adaptation, the correction helped. The worse forecast at zero adaptation $b_E=0$ is therefore revealing: accounting for more of the actual input exposed an error that the simpler model had been able to hide.

\subsection{How much error can a direct fit to network trajectories recover?}
\label{sec:netfits}

The cell-level route improved the forecasts without delivering a general network-aware TF. The complementary question is how much error is recoverable at fixed physiology when network trajectories are the fitting target, and which part of the model must be flexible to recover it. Three models of increasing freedom were fitted to the same 288 training futures (Section~\ref{sec:models}): \thone{} moves 20 threshold coefficients, MF1-MLP-TF frees the shape of both TFs by replacing them with MLPs, and X1-MLP frees the three evolution equations by directly learning the vector fields.

\begin{figure}[hbtp!]
\centering
\includegraphics[width=0.93\textwidth]{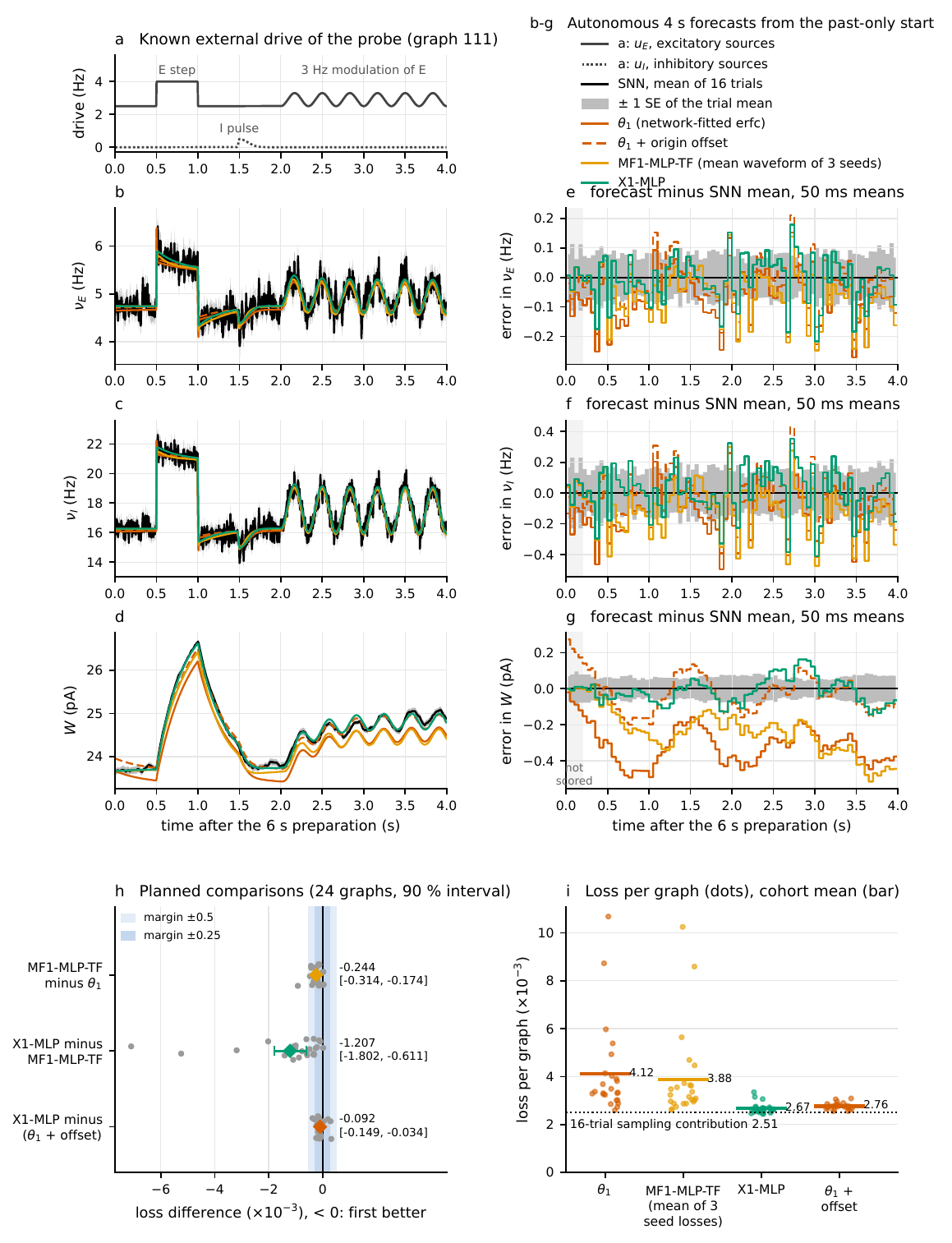}
\caption{\textbf{Models fitted to network trajectories, evaluated on sealed graphs.}
(a)~Known drive of the evoked probe on one sealed graph. (b-d)~Network mean of 16 trials ($\pm1$ standard error) and autonomous forecasts of \thone, \thone{} with the origin offset, MF1-MLP-TF (average waveform of its three seeds) and the selected X1-MLP. (e-g)~The same forecasts as error relative to the network mean, in 50\un{ms} averages; the band is the standard error of the network mean and the shaded first 0.2\un{s} are not scored. (h)~The three comparisons on the 24 sealed graphs (six histories, 16 trials each): per-graph paired loss differences (dots), their mean and two-sided 90\,\% $t$ interval; the bands mark the practical margin $\pm0.0005$ and the sensitivity value $\pm0.00025$. (i)~Loss of each graph (dots) and cohort mean (bars); MF1-MLP-TF is the mean of the losses of its three seeds; the dotted line is the sampling contribution of the 16-trial reference.}
\label{fig:netfits}
\end{figure}

On the sealed cohort (24 graphs, 144 futures) the losses were 0.00412 for \thone, 0.00388 for MF1-MLP-TF, 0.00267 for X1-MLP and 0.00276 for \thone{} with the origin offset, against a 16-trial sampling contribution of 0.00251 (Fig.~\ref{fig:netfits}h,i). We contrasted the models to emphasize what the gain of flexibility brings. \emph{(1) Freeing the TF}: MF1-MLP-TF minus \thone{} is $-0.00024$ $[-0.00031,-0.00017]$. The direction is resolved in favour of the neural TF, and the interval lies inside the pre-declared practical margin of $\pm0.0005$. This makes the erfc threshold fitted to network trajectories practically equivalent to a free neural TF. \emph{(2) Freeing the equations}: X1-MLP minus MF1-MLP-TF is $-0.00121$ $[-0.00180,-0.00061]$, a gain beyond both margins. \emph{(3) The level shift}: X1-MLP minus \thone{} with the origin offset is $-0.00009$ $[-0.00015,-0.00003]$, inside both margins. We stress that the comparator that met the practical-equivalence criterion against the free field is \thone{} with the origin offset (not \thone{} alone). The offset lowered the loss of \thone{} by 0.00136 $[0.00071,0.00201]$ and X1-MLP improved on \thone{} by 0.00145 $[0.00083,0.00207]$. Adding the offset to \thone{} recovers about 94\,\% of the gain of the selected field. This shows that the network-fitted threshold has the capacity to recover most of the error, with a decrease of 76\,\%  relative to the cellular quadratic model.

\paragraph{What the free field learned:} The origin offset is one constant per graph and channel, computed from the observed start before the future begins. A mean field with fixed parameters has a single resting state for all graphs, whereas the resting levels of the networks differ from graph to graph (on the two graphs of Fig.~\ref{fig:cells} the mean adaptation at the start was 22.9 and 21.7\un{pA}, which corresponds to resting excitatory rates about 0.25\un{Hz} apart). Both models start from the resting activity measured separately for each graph. Under the constant preparation drive, \thone{} uses the same population-averaged connectivity and fitted thresholds for all graphs. Its fitted dynamics bring the different starts toward a common resting level. In the selected X1-MLP, the direction in state space that carries these initial differences evolves slowly. The model therefore retains much of each graph's observed resting level over the four-second forecast. Under a longer constant drive, these levels continue to drift slowly (Appendix~\ref{app:learners}). Under the constant probe, the late error of $\nu_E$, in root mean square over the 24 sealed graphs, was 0.11\un{Hz} for \thone, 0.03\un{Hz} for X1-MLP and 0.02\un{Hz} with the offset (mean errors $-0.04$, $-0.01$ and $-0.003$\un{Hz}). What the free field gained over MF1 is therefore essentially the level at which each graph sits, and beyond that level the differences between the models are small compared with the sampling contribution. To check whether this result benefited from sharing the same SNN trials between the starting state and the reference, we used eight trials for the start and the other eight for scoring, then swapped the groups and averaged the results. After accounting for the sampling noise of the eight-trial reference, X1-MLP and \thone{} with the origin offset still had similarly small excess losses ($0.0002$-$0.0003$), compared with $0.0016$ for \thone{} alone.

Figure~\ref{fig:netfits}a-g shows one future. The plotted MF1-MLP-TF curve is the average waveform of the three trained seeds, whereas its score is the average of the losses of the three seeds (0.002876 on this graph, against 0.002859 for the loss of the averaged waveform). Averaging waveforms cancels part of the seed-to-seed error, so only the average of seed losses measures what one trained model achieves.

\paragraph{Cell-level and network-fitted models side by side:} 
We confronted all ten models on the transfer assessment cohort at nominal physiology (Table~\ref{tab:nominal}). The input-law models, none of which was fitted to a network trajectory, recover most of the distance between the cellular quadratic and the network-fitted threshold: C minus \thone{} is $+0.0007$ $[-0.0008,+0.0023]$ and G minus \thone{} $+0.0014$ $[-0.0005,+0.0034]$, with C and G under extrapolation. However, as explained in Section~\ref{sec:compensation}, the good performance (notably better than model J) is partly due to compensation.

\begin{table}[hbtp!]
\centering
\small
\caption{All models at nominal physiology on the twelve graphs of the transfer assessment (48 futures, 12 trials each; every model completed all forecasts). Loss of Eq.~\eqref{eq:loss} and mean RMSE of each channel over $[0.2,4)$\un{s}. The sampling contribution of the 12-trial reference is 0.0034. C, G and J are run under extrapolation (continuation diagnostic).}
\label{tab:nominal}
\begin{tabular}{@{}llrrrr@{}}
\toprule
Model & Fitted to & Loss & $\nu_E$ (Hz) & $\nu_I$ (Hz) & $W$ (pA) \\
\midrule
X1-MLP & network trajectories & 0.0036 & 0.23 & 0.55 & 0.14 \\
\thone{} + origin offset & network trajectories, observed level & 0.0036 & 0.23 & 0.55 & 0.15 \\
MF1-MLP-TF & network trajectories & 0.0056 & 0.27 & 0.60 & 0.57 \\
\thone & network trajectories & 0.0058 & 0.27 & 0.61 & 0.61 \\
C & controlled cells, arrival statistics & 0.0066 & 0.28 & 0.62 & 0.67 \\
G & controlled cells, arrival statistics & 0.0072 & 0.29 & 0.67 & 0.69 \\
J & controlled cells, arrival statistics & 0.0096 & 0.32 & 0.74 & 0.94 \\
Cellular quadratic & isolated cells & 0.0163 & 0.40 & 0.92 & 1.37 \\
\thnn & isolated cells & 0.0315 & 0.56 & 1.21 & 2.31 \\
TVBSim pair & not fitted here & 0.1475 & 1.21 & 2.36 & 5.46 \\
\bottomrule
\end{tabular}
\end{table}

\subsection{Changing the physiology without recalibration}
\label{sec:transfer}

A fitted gain is useful for mechanistic modelling only if it survives a change in the mechanism, especially when future purpose of the models are to predict brain activity under range of physiological parameters \cite{sacha2025computational}. We changed one parameter of the network at a time: $b_E\in\{0,5,20,30,100\}$\un{pA} (nominal 10), $\tau_e\in\{4,4.5,5.5,6\}$\un{ms} and $\tau_i\in\{4,4.5,5.5,6\}$\un{ms} (nominal 5). The synaptic quanta $Q_s$ were kept fixed, so a change of decay time also changes the integrated synaptic conductance, and it applies to recurrent and external synapses of that type alike. Each of the 14 settings (13 changed, plus the nominal one) was simulated on the same twelve new graphs with the same four histories per graph (the constant probe and one Gaussian, one irregular and one oscillatory history) and twelve trials: 48 futures per setting, 672 in all. Each run makes its own preparation under its own physiology, so every forecast starts from the past of the changed network. All models are frozen as calibrated at nominal.

\begin{figure}[hbtp!]
\centering
\includegraphics[width=0.92\textwidth]{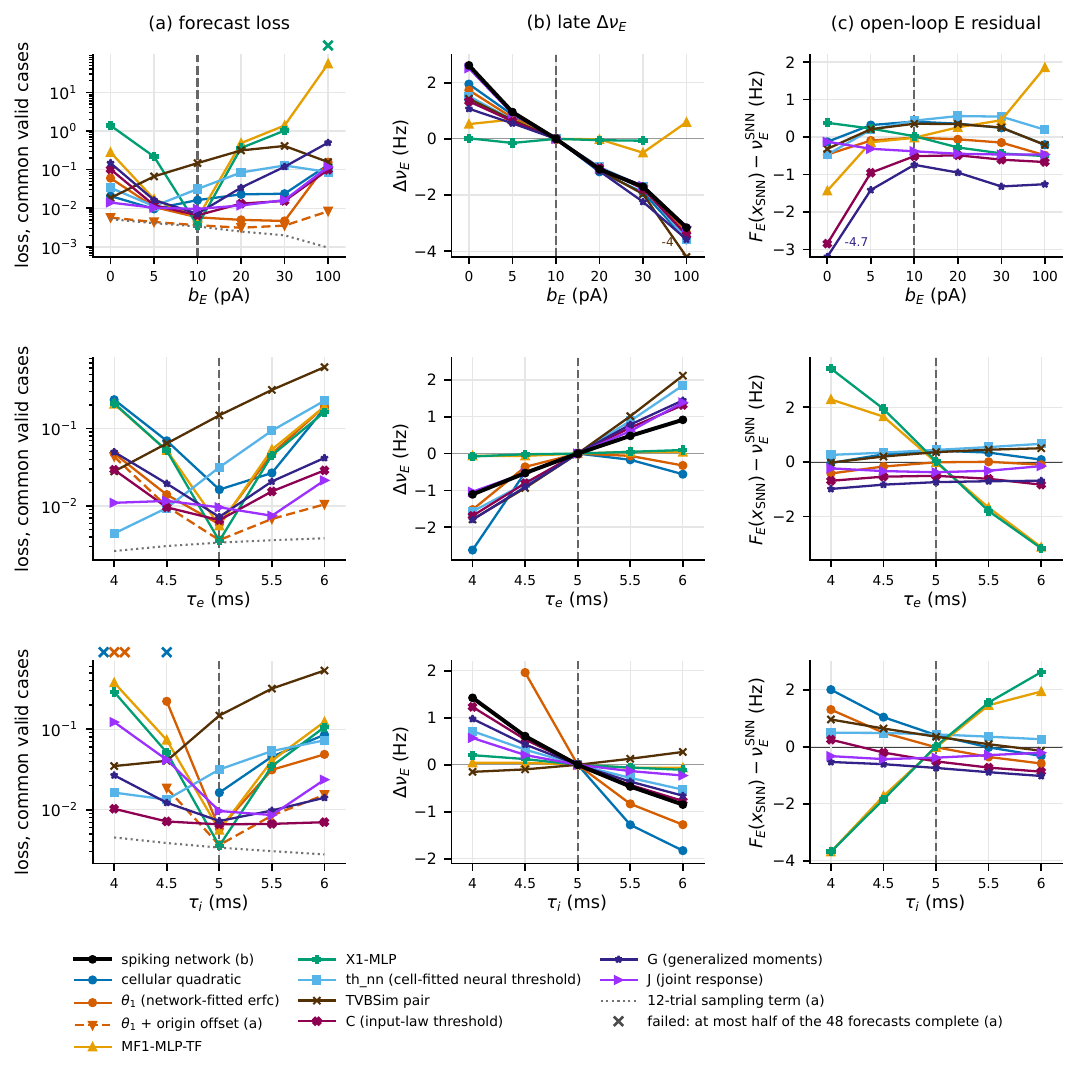}
\caption{\textbf{Frozen models when one physiological parameter is changed.} Rows: adaptation increment $b_E$, excitatory decay $\tau_e$ and inhibitory decay $\tau_i$; the dashed vertical line marks the nominal value. Every setting uses the same twelve graphs, and each forecast starts from the past of the changed network. (a)~Closed-loop loss over $[0.2,4)$\un{s}, mean over the futures completed by all ranked models (logarithmic axis); the dotted line is the 12-trial sampling contribution, and a cross above the axis marks a model that completed at most half of the 48 forecasts of that setting. (b)~Change of the late excitatory rate under the constant probe: mean of $\nu_E$ over $[3,4)$\un{s} at the changed setting minus nominal, paired by graph, for the network (black) and for each model from its own two forecasts. (c)~Open-loop excitatory residual: the excitatory response of each frozen model at the network's own late state (constant probe, $[3,4)$\un{s}) minus the observed rate, averaged over the twelve graphs; above zero the model pushes excitation up at the state the network reaches. For X1-MLP the residual is 5\un{ms} times its learned $\dot\nu_E$; MF1-MLP-TF is the mean of its three seeds; for J the response is its average over the input distribution. \thone{} with the origin offset appears only in~(a), because the offset is added after integration and has no response of its own. C, G and J are shown under extrapolation. A number at the edge of a panel is a value beyond the axis.}
\label{fig:transfer}
\end{figure}

What each model can read differs (Table~\ref{tab:models}). The erfc models (cellular quadratic, \thone, neural threshold, TVBSim pair) take $b_E$ in the adaptation equation and $\tau_e$, $\tau_i$ in the voltage moments; the fitted corrections of \thone{} remain those of the nominal network. MF1-MLP-TF takes $b_E$ in its exact adaptation equation and has no input for a decay time; X1-MLP has no input for any of the three. C, G and J take $b_E$ and the decay times in their moments and kernels. Their statistics maps are frozen: that of C and G were fitted at nominal adaptation only, and the input statistics of J on training networks at $b_E=0$, 10, 30, 60 and 100\un{pA}, all with 5\un{ms} decays. A model is marked as failed at a setting when it completes at most half of the 48 forecasts. The losses of the other models are averaged over the futures that all of them completed (37 to 48 per setting). Figure~\ref{fig:transfer} separates three questions.

\paragraph{How accurate is the autonomous forecast?}

Several models show a broadly U-shaped loss curve, with their best forecasts near the nominal circuit and larger errors as physiology moves away from it (Fig.~\ref{fig:transfer}a). This pattern is clearest for the network-trained neural models and is also visible for C and G. Along the adaptation sweep, X1-MLP reaches a loss of 1.4 at $b_E=0$ and completes just one of 48 forecasts at 100\un{pA}. MF1-MLP-TF completes every forecast, yet at 100\un{pA} its loss reaches 55, with an RMSE of 168\un{pA} in $W$. Giving the model the changed $b_E$ in its adaptation equation still leaves the learned transfer functions to operate in states far from those seen during training. \thone{} retains its advantage over the cellular quadratic at 20 and 30\un{pA}, then loses it at both ends of the adaptation sweep and at longer excitatory decays. At $\tau_i=4$\un{ms}, neither quadratic threshold model completes a forecast.

The input-law models show where accounting for recurrent arrivals helps. They overall present much flatter U-shaped loss curve than network-trained models, showing that they naturally generalize better across circuits. Under continuation, C has the lowest loss at every altered inhibitory decay (0.007-0.010) and stays below 0.03 across the excitatory-decay sweep. Its loss rises to about 0.10 at both ends of the adaptation sweep. J brings that loss down to 0.014 at $b_E=0$ and stays between 0.0075 and 0.021 across excitatory decays, yet its loss reaches about 0.12 at both $\tau_i=4$\un{ms} and $b_E=100$\un{pA}. At strong adaptation, errors in excitation accumulate in $W$ and account for most of J's loss.

The origin offset gives the lowest loss at seven of the 14 settings. However, it uses the altered network's observed starting level, so this gain shows how much forecast error can be recovered by anchoring the model to that level. More broadly, the frozen forecasts reveal how strongly the nominal calibration shapes the predictions. The local refits below recover much of the lost accuracy at $b_E=0$ and $\tau_e=6$\un{ms} with the same threshold form. This motivates training over a wider range of circuits, giving the learned models access to the parameters being varied, guiding their generalization, and which should then be tested against new physiological settings held out from training.

\paragraph{Does the model predict the change?} For each graph we took the late excitatory rate under the constant probe (mean over $[3,4)$\un{s}) at the changed setting minus its value at nominal, for the SNN and for each model from its own two forecasts (Fig.~\ref{fig:transfer}b). Lengthening the excitatory decay to 6\un{ms} raises the network's rate by 0.92\un{Hz}. The neural models barely move ($+0.04$ and $+0.10$\un{Hz}), since they cannot read $\tau_e$. \thone{} and the cellular quadratic predict a decrease ($-0.32$ and $-0.56$\un{Hz}), with the wrong sign on all twelve graphs. Thus, even a transfer function that explicitly uses the changed synaptic parameter can predict the wrong direction of the network's response. The neural threshold, the TVBSim pair, C, G and J have the right sign and overshoot ($+1.3$ to $+2.1$\un{Hz}). 

On development graphs, we reduced the peak conductance $Q_e$ at 6\un{ms} to keep the integrated conductance $Q_e\tau_e$ at its nominal value. The SNN's rate increase nearly vanished ($+0.93$ to $-0.06$\un{Hz}), suggesting that the larger conductance integral was a major contributor to the increase in the fixed-peak sweep. On the other side, \thone{} and the cellular quadratic still predicted decreases of 2.1 and 2.9\un{Hz}, revealing an exaggerated response to the change in synaptic waveform at fixed integral.

J closely followed the effect of changing adaptation on new graphs, including the increase in $\nu_E$ when adaptation was removed (within 0.11\un{Hz} at all five values, whereas C and G predict $+1.33$ and $+1.07$\un{Hz} at $b_E=0$). However, its input statistics had been calibrated at several adaptation strengths, which is not the case of C and G. When inhibitory decay changed, J captured the direction of the response but only about a third of its magnitude. Its accuracy across adaptation settings therefore shows what the input-law approach can recover when calibration spans the relevant changes, while the decay sweeps expose where that accuracy falls short.

\paragraph{What is the response at the network's own state?} 
A model can forecast a rate accurately when an error in one population offsets an error in another through feedback. The open-loop test asks whether the model would maintain the excitatory rate if we gave it the state the network actually reached. For each graph and setting, we average $\nu_E$, $\nu_I$ and $W$ over the 12 trials and the 200 bins in $[3,4)$\un{s} of the constant probe. We evaluate the model once at this mean state $x_{\mathrm{SNN}}$, with the probe drive $u$, and compute
$$
r_E=\mathcal{F}_E(x_{\mathrm{SNN}},u)-\nu_E^{\mathrm{SNN}}
   =T\dot\nu_E^{\mathrm{model}}(x_{\mathrm{SNN}},u).
$$
Here $\mathcal{F}_E$ denotes the excitatory response returned by the model at the given state and drive. For X1-MLP we compute $T\dot\nu_E^{\mathrm{model}}$ directly. A positive residual means that the model would push excitation up at the observed state, and a negative residual means it would push it down. Figure~\ref{fig:transfer}c shows the mean of the 12 graph residuals.

At nominal physiology, all three network-fitted models are within 0.03\un{Hz} of zero. The cellular quadratic, neural threshold and TVBSim push excitation up by 0.35-0.44\un{Hz}, while C, G and J push it down by 0.51, 0.74 and 0.38\un{Hz}, respectively. Changing synaptic decay exposes larger discrepancies in the neural models, up to 3.7\un{Hz} at $\tau_i=4$\un{ms}. At that same setting, the cellular quadratic and \thone{} push excitation up by 2.0 and 1.3\un{Hz}, respectively, and neither completes an autonomous forecast.

J improves the local excitatory response most clearly without adaptation. Its mean residual is $-0.13$\un{Hz} at $b_E=0$, compared with $-2.85$ for C and $-4.75$\un{Hz} for G. Across all 14 settings, J's mean residual stays between $-0.47$ and $-0.13$\un{Hz}, closer to zero than G at every setting and than C at 12. We stress that this advantage can coexist with a worse forecast. At $\tau_i=6$\un{ms}, for instance, J has a smaller absolute open-loop residual ($-0.21$\un{Hz}) than C ($-0.87$\un{Hz}) or G ($-1.03$\un{Hz}), yet both C and G have lower forecast loss and better predicts the change in late excitation. J predicts a fall of 0.23\un{Hz}, C a fall of 0.77\un{Hz}, and the network falls by 0.85\un{Hz}. J is closer to maintaining excitation at the observed state, but the advantage is lost when the populations evolve together, while C follows the change in the network's resting rate more closely across the two settings. This highlights some compensation phenomenon and discrepancies of the models.

The TVBSim pair shows how feedback can conceal a response error. At $b_E=100$\un{pA}, its late excitatory forecast is within 0.07\un{Hz} of the network on every graph, with a mean bias of $+0.02$\un{Hz}. At the observed state, however, its excitatory response is 0.21\un{Hz} too low on average and its inhibitory response is 0.95\un{Hz} too low. In closed loop, the model settles at an inhibitory rate 0.14\un{Hz} below the network's. Substituting that lower rate into the excitatory transfer function, while keeping $\nu_E$ and $W$ at their observed values, reduces the mean excitatory residual from $-0.21$ to $-0.04$\un{Hz}. The lower inhibition offsets most of the excitatory shortfall and explains how the forecast can end so close to the network.

We also asked whether errors in adaptation arise from the adaptation equation itself or from the rate forecast. Driving Eq.~\eqref{eq:mf1} for $W$ with the observed excitatory rate reproduced the network's adaptation over four seconds with an RMSE of at most 0.011\un{pA} across 14 trajectories on one graph spanning seven physiological settings, compared with 3.89\un{pA} for the autonomous forecast of C on the Gaussian-pulse trajectory at $b_E=100$\un{pA}. Thus, for models retaining this equation, adaptation errors arise predominantly from errors in the excitatory rate supplied to it, although this test leaves open how much the resulting adaptation error feeds back onto excitation. This results is actually quite expected because the AdEx neurons in the network are ruled by the same equation.

\paragraph{Local refits:} To separate the functional form from its coefficients, the 20 corrections of \thone{} were refitted at two settings chosen before any refit was run, $b_E=0$ and $\tau_e=6$\un{ms}. Each refit was trained on four further graphs simulated at that setting (four histories, twelve trials, never scored) and assessed on the twelve transfer graphs. The loss fell from 0.062 to 0.012 at $b_E=0$ (refit minus frozen $-0.050$ $[-0.067,-0.033]$) and from 0.208 to 0.008 at $\tau_e=6$\un{ms} ($-0.200$ $[-0.238,-0.161]$); the late bias of $\nu_E$ fell from $-0.90$ to $-0.15$\un{Hz} and from $-1.26$ to $-0.08$\un{Hz}. The erfc form can therefore represent the changed networks; what does not transfer is the set of coefficients fitted at nominal configuration. This open doors for training on a broader range of physiological parameters and settings to improve generalization and transferability. However, this was out of the scope of this study, as we used network-trained models mostly as diagnostic tools for mechanistic models.

\subsection{Coupling the mean fields: a pulse one and two links away}
\label{sec:grid}

We first wonder what does an isolated node predict? Whole-brain models pass the response of one node on to the next, so we coupled nine copies of each model on a grid and followed a pulse applied to one corner. With 16 afferents per neighbour, the centre retained on average 2.81\,\% of the source peak (ten models, equal weights; range 1.71-3.86\,\%), against 2.40\,\% for the isolated-node estimate. The observed ratio exceeded the estimate by 12-34\,\% in nine models; so an isolated node gives the scale of the first link and is a little low. MF1-MLP-TF is the exception, it transmitted 1.71\,\% against an estimated 3.29\,\%, about half of what its isolated response suggests. For the next link we reused the same isolated gain, as if the opposite corner listened to the centre alone. The observed ratio of the opposite-corner peak to the centre peak (3.3-6.7\,\%) was 1.5-3.3 times this estimate. In fact, the opposite corner also receives the pulse through its two other neighbours, along longer routes, so this ratio is not a one-link quantity, and the runs do not separate the routes. The pulse was nevertheless strongly attenuated: the opposite-corner peak was 1.0-7.8\un{mHz}, less than 0.3\,\% of the source peak (1.4-3.8\un{Hz}).

We then wondered whether similar source responses stay similar downstream? We called two models similar at the source when their evoked rates at the stimulated corner differed, throughout $[1.8,2.7)$\un{s}, by at most 10\,\% of the mean of their two source peaks. Three of the 45 pairs qualified, those formed by \thnn, \ratenn{} and C. Two links away, their 100\un{ms} means differed by at most 0.30\un{mHz}: in absolute terms, models that agreed at the source still agreed at the opposite corner. However, the responses there were themselves small (0.6-0.9\un{mHz}), and the same differences amount to 16-41\,\% of the mean response of the pair. C and G source waveforms differed by 23\,\% of their mean peak and did not meet the criterion. With each grid broadcasting its own source waveform, doubling $K_{\mathrm{link}}$ from 16 to 32 raised the centre peak in both C and G, though with different factors. Over the 100\un{ms} after the drive peak, the mean evoked rate moved in opposite direction (fell by 22\,\% in C and rose by 19\,\% in G). We then prescribed the same source waveform for both grids at every strength. Doubling the link weight doubled the direct pulse input from the corner, and both centre peaks rose, again with different factors. The 100\un{ms} mean stayed nearly constant in C and rose by about 40\,\% in G. Thus, the response to stronger coupling depends on how the receiving grid processes the pulse over time. C was not alone: this mean was lower at 32 than at 16 in four of the ten models and higher in six. In fact, stronger links also carry more resting activity, which moves the operating point of every node (at 16, the no-pulse rate of the centre was 0.4-1.3\un{Hz} above that of an isolated node). 

Therefore, for large scale models such as whole-brain models, a larger distant response needs not indicate stronger connectivity. Before reading it that way, one should test how the receiving populations respond to a common input at their coupled operating points in order to help distinguishing the effects of local responsiveness and connection strength. However, we stress that these are predictions for one pulse and one grid, and without a spiking reference at the receiving nodes they do not say which model is right.

\section{Discussion}

When a mean-field model fails to reproduce the activity of its underlying spiking network, identifying which approximation limits its accuracy is often difficult. By selectively replacing components of a mechanistic reduction with learned alternatives, we examined where forecast accuracy could be recovered and which physiological assumptions warranted further investigation. At the reference physiology, changing what the transfer function was fitted to mattered more than giving it a more flexible shape. A more accurate fit to isolated-cell firing rates worsened the network forecast (Fig.~\ref{fig:cells}). Once fitted to network trajectories, however, adjusting only the effective threshold matched the accuracy of learning both transfer functions within a prespecified margin, while retaining the explicit dependence on cellular and synaptic parameters. The selected X1-MLP gave the lowest forecast loss, but correcting the threshold model for each graph's observed prestimulus resting level recovered 94\,\% of that additional gain (Fig.~\ref{fig:netfits}). Together, these comparisons identify two priorities for improving mechanistic forecasts. The first is to account for the temporal structure and heterogeneity of recurrent input when calibrating the cellular response (Fig.~\ref{fig:inputlaw}). The second, when forecasting a particular connectivity realization, is to preserve its characteristic resting activity.

\paragraph{Recurrent input changes the cellular response:}
Replaying recorded arrivals into isolated neurons reduced excitatory firing at the same mean input rates and adaptation. A transfer function calibrated with independent Poisson arrivals is therefore fitted to a different input regime from the one the recurrent network generates. C and G account for measured E-I pairing and slow excitatory modulation in different ways. J also represents regular inhibition and averages the response over the different mean inputs received by neurons. These models use network arrival statistics and controlled cell measurements for calibration. At nominal physiology, C and G approached the accuracy of \thone{} on new graphs without fitting population trajectories (Table~\ref{tab:nominal} and Appendix~\ref{app:cost}). Their gains recover part of what direct network fitting achieves. The remaining errors, particularly for C and G at low adaptation and for J with fast inhibition or strong adaptation, identify conditions where the input-law description needs further work.

\paragraph{Graph-specific resting levels and the prediction target:}
Both \thone{} and X1-MLP start from the observed state of each graph. Under constant drive, the fitted \thone{} dynamics relax towards a common resting level. The selected X1-MLP evolves slowly along a direction that lets differences between starting states persist over the four-second forecast (Appendix~\ref{app:learners}). Adding an offset to the \thone{} forecast based on the observed start recovered about 94\,\% of X1-MLP's gain over \thone{} alone. Preserving the resting level therefore matters when forecasting a particular network. A mechanistic model could use graph-specific input statistics or a correction inferred from preparation activity to account these variability. Where representative network trajectories are available, fitting the threshold directly also offers a way to improve forecast accuracy while retaining the mean-field equations. However, one may want a mean field to target the average response of a family of networks with shared physiology and connectivity statistics. For that objective, the benchmark would compare forecasts with the SNN response averaged over graph realizations as well as trials. The variation between graphs can be reported as a spread around that mean, leaving model development free to focus on calibrating the mechanistic transfer function to the recurrent inputs that shape the population response.

\paragraph{A good trajectory can mask a local error:}
There are at least two ways for errors to compensate in these experiments. At the level of the cellular response, an ablation of a separate joint-response candidate showed that averaging over neurons raised excitation without adaptation, while pairing and regular inhibition lowered it by nearly as much. Accounting for timing alone can therefore move a forecast farther from the network by removing part of that cancellation. At the population level, errors in different channels can offset one another through feedback. At strong adaptation, the TVBSim pair predicted the late excitatory rate closely. Evaluating it at the observed network state revealed an excitatory shortfall, most of which disappeared when we substituted the model's lower inhibitory rate. This compensation occurs in the dynamics, before the errors in each channel are squared and scored. The tests thus answer complementary questions. Replay tests what the arrivals do to the cell, an open-loop evaluation tests the model's response at the observed state, and changing a physiological parameter tests whether the model follows the network's response to that intervention. We suggest reporting these tests whenever a TF is judged by the trajectories of its mean field.

\paragraph{Transfer depends on what the calibration spans:}
The network-fitted models forecasted new graphs well at nominal physiology, and their accuracy generally declined when physiology changed. Giving a model the changed parameter helps it to represent the intervention, but the fitted response still matters. For example, \thone{} uses the synaptic decay times in its voltage moments and nevertheless predicted the wrong direction of the excitatory rate change when excitatory decay was lengthened. J performed well without adaptation on new graphs, at an adaptation strength that had informed its input statistics. Across the inhibitory-decay sweep, which went beyond the decay times used in its calibration, J predicted the right direction of the change in late excitation but recovered only about a third of its magnitude. Refitting the same 20 threshold corrections restored much of the accuracy at two changed settings. The sensitivity to adaptation strength in Fig.~\ref{fig:transfer} is particularly relevant when modelling transitions between brain states. In AdEx networks, increasing $b_E$ can alter the temporal structure of recurrent input and drive a transition from asynchronous activity to alternating Up and Down states \cite{goldman2023comprehensive}. A transfer function calibrated in one regime may therefore misrepresent the emergence or stability of another. Predicting such transitions requires establishing the range of validity of the fitted response across adaptation strengths, ideally through broader calibration and validation on physiological settings held out from training. One promising direction is to condition the learned dynamics on microscopic physiological parameters, for instance by including them as additional inputs to the MLP, as Breyton et al.~\cite{breyton2025data} did for connection probability. Trained across a sufficiently diverse range of circuits, such models could simply and accurately learn how microscopic changes shape macroscopic dynamics without requiring an explicit complex analytical derivation of each effect, at the cost of reduced mechanistic interpretability.

\paragraph{Limitations:}

The main forecast benchmark used one family of 10,000-neuron circuits, each with one excitatory and one inhibitory population and the same within-circuit connection probability. We scored four-second forecasts under a common preparation protocol and a set of prescribed drive histories. In a separate $3\times3$ grid of identical mean fields, delayed excitation from neighbouring nodes made each node's drive depend on the evolving grid. We varied link strength for one pulse waveform and one topology at nominal physiology. Assessing the accuracy of these transmission predictions would require a coupled spiking reference. In the decay sweeps, we varied one decay time at a time while holding peak conductance fixed. This changed both the time course and the integral of the conductance evoked by a spike. The transfer tests also probed how frozen fits behave beyond their calibration support. C and G continued beyond that support in 506 and 523 of their 672 forecasts, respectively, and J evaluated some out-of-support quadrature nodes in every transfer forecast. The TVBSim comparison concerns the particular coefficient pair previously used in our group.

Learned replacements provide an empirical benchmark for testing mechanistic approximations. When a learned replacement improves forecasts on held-out graphs, the gain shows how much error can be recovered in the tested task. How much more could be recovered remains open. When a learned model matches or falls short of the mechanistic model, the comparison alone cannot tell us whether the approximation is adequate or whether the learner was limited by its training data, architecture or optimisation. We therefore expanded the training set, examined learning curves and tested whether the fitting procedure could recover known dynamics (Appendix~\ref{app:learners}). On the sealed graphs, the selected X1-MLP reached a loss of 0.00267, close to the estimated sampling contribution of 0.00251 for the 16-trial reference. Its practical equivalence to \thone{} with the origin offset is therefore informative for this forecast task, and would not have been possible without comparison with the sampling error. The result still depends on the fitted learner. Four of eight X1-MLP initializations met the selection rule, and the neural fits stopped at their evaluation budgets.

Even the best four-second forecasts missed part of the response in the first few milliseconds after an abrupt drop in drive. This discrepancy could reflect an inaccurate evolution law for $X_1$, or it could indicate that the current rates, adaptation and drive are necessary but not sufficient, and omit information about recent input, such as synaptic conductances still in decay. Distinguishing these explanations requires testing whether additional state information improves the short-time prediction. Training for broad physiological transfer and recovering the full gain of network fitting through mechanistic corrections remain separate questions.

\subsection{Conclusion}

For the AdEx network studied here, the choice of calibration target mattered more than the flexibility of the transfer function. Improving the fit to isolated neurons worsened network forecasts, whereas accounting for the statistics of recurrent input substantially improved them. Furthermore, refitting the effective threshold to network trajectories and preserving each network's observed resting level recovered nearly all the accuracy gained by learning the full population dynamics, while retaining the mechanistic structure of the original mean field.

An important consequence of our findings is that improving one approximation can worsen a forecast when several errors compensate. Understanding these interactions requires examining the response of the model at observed network states and under physiological perturbations, alongside its autonomous forecasts.

More broadly, learned models provide a way to diagnose the limitations of mechanistic reductions and guide their improvement. They also offer a practical alternative when accounting for additional mechanisms becomes analytically challenging. Extending these approaches across physiological regimes is a promising direction towards more accurate and generalizable models of population activity.

\section*{Author contributions}

Y.B: Conceptualization, Formal analysis, Investigation, Methodology, Visualization, Writing -- original draft, Writing -- review \& editing.\\
A.E: Writing -- review \& editing.\\
H.M: Writing -- review \& editing.\\
A.D: Supervision, Writing -- review \& editing. \\
All authors contributed to the article and approved the submitted version.

\section*{Code and data availability}

The code reproducing all the results and figures of this publication is available at\\ \href{https://github.com/YannaelB/SciML_MF1_diagnostic}{YannaelB/SciML\_MF1\_diagnostic}. Seven notebooks follow the sections of the paper and run on a laptop. Data is either available, or can precisely be regenerated.

\section*{Funding}

Research supported by the CNRS and Paris-Saclay University, and by grants from the European Community (Virtual Brain Twin project 101137289, EBRAINS 2.0 project 101147319).

\section*{Conflict of interest}

The authors declared that this work was conducted in the absence of any commercial or financial relationships that could be construed as a potential conflict of interest.

\section*{Declaration of AI use}

Large language models were used, under the direction of the first author, as coding and brainstorming assistants.

\printbibliography

\appendix

\section{Validation of the learners}
\label{app:learners}

For each graph and input history, the model makes one forecast from the observed starting state and prescribed drive. Individual spiking-network trials differ because each receives a new realisation of the random spike arrivals. We therefore fitted and tested the learners against 16-trial means to measure how well they predict the reproducible population response, as they represent deterministic first-order mean-field (Section~\ref{sec:score}). However, inter-trials variability contains information, and one may prefer to fit on single trials.

\textbf{Can the learners reproduce known dynamics?}
We trained the learners on noise-free trajectories generated by a known mean field (the teacher). An initial test required accuracy over four seconds and over short intervals of 20--100\un{ms} from known states. No fitting procedure passed consistently across initializations. Most misses occurred just after large changes in drive. We then tested recovery of \thone{} over the window used to score the average network forecasts, $[0.2,4)$\un{s}. Two of three MF1-MLP-TF fits met the prescribed tolerances on all 48 test trajectories, and all three X1-MLP fits did so on all 120 in their test. The tolerances were trajectory RMSEs of 0.02\un{Hz}, 0.10\un{Hz} and 1\un{pA} for $\nu_E$, $\nu_I$ and $W$. Both learners could thus reproduce the mechanistic model on this task, validating the hypothesis that MLPs can recover a known function and perform at least as good as it. Recovery was less consistent when the teacher was itself a previously fitted neural model.

\textbf{Choice of data and model size:}
All three network fits used 24 graphs, 12 input histories per graph and 16 trials per history. For MF1-MLP-TF, increasing the histories from eight to twelve helped more than doubling the trials from eight to sixteen. X1-MLP showed no consistent gain from either change, except increasing the graphs. We retained one hidden layer of 16 units because it outperformed two layers of 32 in the pilot with our least-squares solver. Halving the integration step showed little effect, and 
Levenberg--Marquardt solver performed better than Adam and L-BFGS. The full-data comparison of depths remains open. Halving the integration step of the SNN simulations also showed minimal effects. On the development set, gradient-boosted regression trees and a discrete-time MLP predicted the next 5\un{ms} bin more accurately than carrying forward the observed state, but both had higher four-second forecast loss than \thone{} when they used their own predictions as inputs. Training and development losses changed little with further fitting at the four-second horizon, although the solver reached its evaluation limit at every stage.

\textbf{Sensitivity to the initial weights:}
The three MF1-MLP-TF fits gave nearly identical losses on the sealed graphs. An X1-MLP fit had to complete every forecast on 18 selection graphs, keep each channel's last-second error within bounds, and improve on the mean MF1-MLP-TF loss by at least 0.0005. Four of eight initializations passed. These four retained the differences between graphs' resting levels. Three others relaxed towards a common level, and one drifted too far on new inputs despite a low development loss. We selected the lowest-loss eligible fit before the sealed test. Under constant drive its excitatory rate changed by up to 0.10\un{Hz} between 4 and 20\un{s}. Measuring forecast error over that interval would require matching spiking-network runs.

\textbf{The first few milliseconds:}
After an abrupt drop in excitatory drive, the network's excitatory rate returned to the constant-drive reference in the first 5\un{ms}, then fell about 1\un{Hz} below it over the next 15\un{ms}. All three network-fitted models predicted the undershoot too early. In a separate experiment, even after restarting \thone{} from the rates and adaptation measured in each run, it overestimated the effect of brief excitatory stimulation by 0.37\un{Hz} in the first bin. Synaptic conductances can carry the effect of recent spikes through the switch. A pilot detected this carryover, but adding the measured conductances gave no clear gain in predicting responses on held-out graphs.

On the sealed graphs the selected X1-MLP reached a loss of 0.00267, close to the 0.00251 expected from finite sampling. This establishes an attainable accuracy for four-second forecasts at the reference physiology. We stress that the training data, architecture, objective and optimizer remain empirical choices worth testing again when the inputs or forecast horizon change.

\section{Calibration data and computational cost}
\label{app:cost}

Table~\ref{tab:cost} gives the number of cell measurements and network runs used to calibrate the transfer functions. Table~\ref{tab:cohorts} gives the network trajectories used for direct fitting and evaluation. The distinction matters for C, G and J: network runs supply their input statistics, while controlled single-cell simulations supply the firing rates they are fitted to.

\begin{table}[htbp]
\centering
\small
\caption{Data used to develop the cell-fitted transfer functions. A condition specifies the cell type, input statistics and adaptation. Realisations repeat a condition with independently generated arrivals. The full data sets include validation and control conditions; the fitted column counts only conditions used to fit the firing-rate response. The remaining conditions were generated for model selection, held-out evaluation, and diagnostic tests of alternative input laws or model variants. Models listed together share one data set.}
\label{tab:cost}
\begin{tabularx}{\textwidth}{@{}lrrrX@{}}
\toprule
Model & Conditions & Fitted & Realisations & Network data for input statistics \\
\midrule
Independent-input TFs
  & 2,297 & 1,422 & 297,088 & 0 (independent Poisson inputs specified directly) \\
C and G
  & 2,297 & 1,435 & 209,728 & 32 stationary and 64 evoked runs on two graphs at nominal adaptation \\
J
  & 1,348 & 297 & 27,456 & 40 stationary runs for the statistics map, plus training-network measurements of inhibitory regularity and rate dispersion \\
Lean C
  & 532 & 384 & 4,256 & 40 stationary runs spanning five adaptation strengths \\
\bottomrule
\end{tabularx}
\end{table}

\textbf{Calibration cost:}
A 10\un{s} network simulation took 75-130\un{s} on one laptop CPU core. Network trials and cell conditions can easily run in parallel across cores. All models, including the small MLPs, were fitted on CPUs.

We measured the cost of a reduced calibration, \emph{Lean C}, using eight cell realisations per condition. Generating the data and fitting the model took 1.58 core-hours in total, mostly for the network simulations. On two new graphs under continuation, Lean C matched the full C forecasts within the prespecified margins in 20 of 24 cases. It met the margins at every tested $b_E\geq5$\un{pA} and missed them at 0 and 2.5\un{pA}. The strict forecasts left calibration support in all 24 cases. For comparison, a separate recalibration at $p=0.04$ using the full C/G fitting and validation set (1,928 conditions, 183,040 realisations) and a 40-run statistics map took about 2.4 core-hours. The C and G models in the main figures used the nominal-adaptation map in Table~\ref{tab:cost} and were not timed separately.

For direct network fitting, \thone{}, MF1-MLP-TF and X1-MLP shared 288 training trajectories: 12 drive histories on each of 24 graphs, with each target trajectory averaged over 16 trials. Each local refit of \thone{} used 16 training trajectories at the changed physiology (four graphs and four histories), each averaged over 12 trials.

\begin{table}[htbp]
\centering
\small
\caption{Network cohorts used for fitting and evaluation. The seven cohorts use disjoint graphs. Histories are counted per graph at each physiological setting, and trials are counted per graph-history pair. Each trial is one 10\un{s} network run.}
\label{tab:cohorts}
\begin{tabular}{@{}lrrrrr@{}}
\toprule
Cohort & Settings & Graphs & Histories & Trials & Runs \\
\midrule
First test of cell-fitted TFs       &  1 &  2 &  3 &  8 &     48 \\
Network-model training              &  1 & 24 & 12 & 16 & 4,608 \\
Development and model selection     &  1 &  6 &  8 & 16 &    768 \\
Earlier assessment                  &  1 &  6 &  7 & 16 &    672 \\
Sealed test                         &  1 & 24 &  6 & 16 & 2,304 \\
Physiological transfer              & 14 & 12 &  4 & 12 & 8,064 \\
Training for local \thone{} refits  &  2 &  4 &  4 & 12 &    384 \\
\bottomrule
\end{tabular}
\end{table}

\textbf{Inference cost:}
On the same core, a 10\un{s} forecast with our NumPy implementation took about 2.5\un{s} for X1-MLP, 14\un{s} for \thone{} and 126-151\un{s} for J (0.5\un{ms} steps for all). These times include substantial interpreter overhead. In the FLOP-equivalent convention of \cite{bossard2026mechanistic}, one evaluation of the right-hand side costs about 230 operations for \thone, $1.4\times10^{3}$ for X1-MLP and $6\times10^{5}$ for J, giving about $2\times10^{6}$, $1\times10^{7}$ and $5\times10^{9}$ per biological second at these steps, against about $4\times10^{9}$ for the spiking network.

\thone{} ran slower than X1-MLP although one evaluation needs six times fewer operations. It is because our implementation calls several checking functions, making a slow interpreter that could likely be optimized. J is expensive because every evaluation integrates over 81 input nodes and 128 frequencies per population and solves the adaptation at each node. We stress that this cost depends neither on the number of neurons nor on the complexity of the neuron model, which is absorbed in the fitted threshold, whereas the cost of the spiking network grows with both. X1-MLP was fitted to the same 288 trajectories as \thone{} in a similar time, and costs about the same per biological second. Learned fields that take physiological parameters as inputs could therefore become serious competitors of more mechanistic mean fields, provided their training spans those parameters (without such inputs, X1-MLP did not transfer, and each added setting requires its own network runs).


\section{Derivation of the input-laws and the joint response (C, G and J models)}
\label{app:derivations}

In the replay experiment, neurons fired less often under recorded input than under independent Poisson input at the same mean rates and adaptation (Section~\ref{sec:inputlaw}). C uses arrival counts to adjust the effective threshold. G calculates how the timing of arrivals changes voltage fluctuations. J also accounts for regular inhibition, corrects the mean voltage and averages the response over neurons with different mean inputs.

\subsection{From recorded arrivals to an input law}

During calibration, we generate synaptic arrivals for isolated cells using the laws in Table~\ref{tab:arrival_law}. During a forecast, we need only the statistics of these arrivals. At each evaluation, a map fitted to the network recordings the paired fraction and modulation depth from the current population rates and drive (Section~\ref{sec:inputlaw}). We then calculate the stationary response for these inputs and the current adaptation without generating any spikes.

\begin{table}[H]
\centering
\small
\caption{Features of recurrent input and their representation in the transfer functions. The Fano factor was measured in 25\un{ms} windows.}
\label{tab:arrival_law}
\begin{tabularx}{\textwidth}{@{}LLL@{}}
\toprule
Network observation & Model assumption & Quantities used \\
\midrule
Excess E-I coincidences, with inhibition lagging by about 0.6\un{ms}
& One excitatory event followed by one inhibitory event (C, G, J)
& Paired fraction $\rho$, pair rate $c$ and delay $\delta$ \\
\addlinespace
Excitatory counts vary more than Poisson counts (Fano factor 1.22)
& The unpaired excitatory rate switches between two levels (C, G, J)
& Modulation depth $a_e$ and correlation time $\tau_c$ \\
\addlinespace
Inhibitory counts vary less than Poisson counts (Fano factor 0.78)
& Independent inhibitory streams with a minimum interval within each stream (J)
& Stream rate $\eta\nu_I$, gap $d$ and gamma shape $\vartheta$ \\
\addlinespace
Neurons in the same population receive different mean inputs (intra-population heterogeneity)
& A distribution of recurrent arrival rates across target neurons (J)
& Mean in-degree $K_s$, connection probability $p$ and presynaptic rate dispersion $\mathrm{CV}_s$ \\
\bottomrule
\end{tabularx}
\end{table}

Let $L_e$ and $L_i$ be the mean recurrent arrival rates at one target neuron. C and G use the population means $L_e=K_e\nu_E$ and $L_i=K_i\nu_I$. J allows them to vary across neurons. Independent external Poisson trains add $K_eu_E$ and $K_iu_I$ events per second, giving total rates $\lambda_e=L_e+K_eu_E$ and $\lambda_i=L_i+K_iu_I$.

A Poisson process generates recurrent pairs, each consisting of an excitatory event followed after a delay $\delta$ by an inhibitory event. The paired fraction is $\rho=c/\min(\lambda^{rec}_e,\lambda^{rec}_i)$, constrained between 0 and 1 because the pair rate cannot exceed the smaller recurrent rate.
We then substract the pair rate $c$ from both recurrent rates to obtain the unpaired rates $r_e=L_e-c$ and $r_i=L_i-c$.
Unpaired inhibition is Poisson in C and G. J changes its timing while preserving $r_i$.

\subsection{How arrival timing changes the voltage fluctuations in G}

We use a phenomenological model to represent the excess of variability of excitatory counts ($F_f>1$), such that the unpaired rate $r_e$ alternates between two levels of depth $a_e$ with the switching process $Z(t)$. The arrivals are Poisson with rate 
$$
R_e(t)=r_e[1+a_e Z(t)],\qquad 0\leq a_e<1,\qquad
Z(t)=
\begin{cases}
-1 & \text{during a low-rate period},\\
+1 & \text{during a high-rate period}.
\end{cases}
$$ 
$Z(t)$ is a symmetric random telegraph process with switching rate $1/(2\tau_c)$ and correlation of a level decaying as $\mathbb E[Z(t)Z(t+\ell)]=e^{-|\ell|/\tau_c}$

During forecast,
$$
\rho_s=\operatorname{sigmoid}\bigl(Q_s(z)\bigr),\qquad
a_{e,s}=0.95\,\operatorname{sigmoid}\bigl(\ell_s(z)\bigr).
$$
where z is the standardized $(\nu_E,\nu_I,\nu_E/(\nu_E+u_E))$, $s \in \{E,I\}$, with $Q_s$ and $\ell_s$ respectively quadratic and linear polynomials fitted on training populations. $\delta$ and $\tau_c$ are frozen from training on same cohort.

\paragraph{The voltage moments for this law:}
As in the classical calculation, we linearize the non-spiking membrane around its mean $\mu_0$, at fixed adaptation, with total conductance $G_0$ \cite{kuhn2004neuronal,richardson2005synaptic,zerlaut2018modeling}. One arrival increases the conductance by $Q_s e^{-t/\tau_s}\mathcal{H}(t)$. With $\tau_m=C_m/G_0$ and $U_s=Q_s(E_s-\mu_0)/G_0$, the resulting voltage deflection satisfies
$$
\tau_m\dot v_s=-v_s+U_s e^{-t/\tau_s},\qquad
v_s(t)=U_s\tau_s k_s(t),\qquad
k_s(t)=\frac{e^{-t/\tau_s}-e^{-t/\tau_m}}{\tau_s-\tau_m}.
$$
Its shape $k_s$ has unit area, so $A_s=U_s\tau_s$ is the signed area of the deflection ($E_i<\mu_0<E_e$ gives $A_e>0$ and $A_i<0$).

For a Poisson train, Campbell's theorem states that the variance of the sum of the responses is the arrival rate times the integral of the squared response, which gives $\sigma_{\mathrm{P}}^2$. Since the Poisson contribution at mean rates $\lambda_s$ is already accounted in $\sigma_{\mathrm{P}}^2$, we then need to calculate the additional contribution of variation of the pairing and modulation.

The response to a pair is $A_e k_e(t)+A_i k_i(t-\delta)$. The extra term $\Delta\sigma_{\mathrm{pair}}$ measures their overlap,
$$
\sigma_{\mathrm{P}}^2=\sum_{s=e,i}\lambda_s A_s^2\int_0^\infty k_s(t)^2\,dt
=\sum_{s=e,i}\frac{\lambda_s A_s^2}{2(\tau_s+\tau_m)}, \quad
\Delta\sigma_{\mathrm{pair}}^2=2cA_eA_iP(\delta),\quad
P(\delta)=\int_0^\infty k_e(t+\delta)k_i(t)\,dt .
$$
Both $k_s(t)$ being positive, and $A_eA_i<0$ makes the cross term negative, with synaptic cancellation weakening to zero as $\delta$ grows.

The rate fluctuations also move the conditional mean voltage. Filtering their covariance through the response to one arrival gives

\begin{equation*}
\begin{aligned}
\Delta\sigma_{\mathrm{mod}}^2
&=\operatorname{Var}\!\left(\mathbb E[V_e(t)\mid Z]\right) = (A_e r_e a_e)^2
\int_0^\infty\!\!\int_0^\infty
k_e(t)k_e(t')\, \mathbb E[Z(l-t)Z(l-t')] dt\,dt' \\
\Delta\sigma_{\mathrm{mod}}^2 
&= (A_e r_e a_e)^2 K_{ee},\quad
K_{ee}=\int_0^\infty\!\!\int_0^\infty
k_e(t)k_e(t')e^{-|t-t'|/\tau_c}\,dt\,dt'.
\end{aligned}
\end{equation*}
The term is positive, burstier excitation raises the voltage variance, with fast switching $\tau_c$ reducing to zero the contribution.

In total, the variation of the voltage is
$$
\sigma_V^2 = \sigma_{\mathrm{P}}^2 + \Delta\sigma_{\mathrm{pair}}^2 +\Delta\sigma_{\mathrm{mod}}^2
= \sum_{s=e,i}\frac{\lambda_s A_s^2}{2(\tau_s+\tau_m)} + 2cA_eA_iP(\delta) + (A_e r_e a_e)^2 K_{ee} \, .
$$

Let $C_V(\ell)=\operatorname{Cov}(V(t),V(t+\ell))$. The correlation time is the area under the normalized autocovariance for positive lags. The spectrum at zero frequency, $S_V(0)$, integrates the covariance over both signs of the lag,
$$
\tau_V=\int_0^\infty\frac{C_V(\ell)}{\sigma_V^2}\,d\ell
=\frac{S_V(0)}{2\sigma_V^2}.
$$
Equivalently, $S_V(0)$ is the variance per unit time of the voltage integrated over a long window $T_S$ where arrivals contribute with their entire area $A_s$ to the integral:
$$
S_V(0)=\lim_{T_S \to\infty}
\frac{\operatorname{Var}(A_e n_e+A_i n_i)}{T_S}
=\lambda_e A_e^2+\lambda_i A_i^2+2cA_eA_i+2\tau_c(A_e r_ea_e)^2 \, ,
$$
with $n_e$ and $n_i$ count all arrivals in a window of length $T_S$, $\operatorname{Cov}(n_e,n_i) = c\,T_S$ and $\operatorname{Var}(n_e)=\lambda_eT_S+
2(r_ea_e)^2\int_0^{T_S}(T_S-\ell)e^{-\ell/\tau_c}\,d\ell$. The pair delay affects the instantaneous variance through $P(\delta)$, which vanish for long-window limit.

For $c=0$ and $a_e=0$, the added terms vanish and both moments equal the classical ones exactly. At rest, $P(\delta)/P(0)\simeq0.98$ and $K_{ee}\simeq0.24$. The inhibitory partner arrives early enough to cancel nearly as much excitation as a simultaneous event would, while the membrane and synapse smooth away most of the modulation. The three contributions to $\sigma_V^2$ are $14.3-2.6+1.0=12.7$\un{mV^2}. Thus G lowers $\sigma_V$ from 3.78 to 3.56\un{mV}, with only a small change in $\tau_V$ from 7.76 to 7.83\un{ms}. G uses these values with $\mu_0$ in Eq.~\eqref{eq:erfc}.

\subsection{How arrival counts shift the threshold in C}

Conversely to G, C keeps the classical voltage moments and fits the threshold shift $(\gamma_1+\gamma_2\tilde\mu_V)\kappa+\gamma_3\epsilon_e$ of Eq.~\eqref{eq:C} to controlled cells.
$\kappa = (c T_S)/(\sqrt{\lambda_e T_S \lambda_i T_S})$ accounts for pairing effects, $ F_f= 1+\epsilon_e = (\lambda_e T_S + (r_e a_e)^2 2\tau_c T_S)/(\lambda_e T_S)$ represents the excess of excitatory fluctuations. Therefore, fitting $(\gamma_1, \gamma_2, \gamma_3)$ enables to shift the threshold in proportion to the amount of pairing, the voltage-depending pairing canceling, and the excess of busrtiness of excitation, respectively. At rest, $\kappa\simeq0.19$ and $\epsilon_e\simeq0.20$. The three terms contribute $+0.59$, $-0.21$ and $-0.04$\un{mV}, raising the threshold by 0.34\un{mV} and lowering the predicted rate.

For the calibration, we stimulated isolated RS and FS cells at fixed adaptation with synthetic arrivals from the input law above, using independent Poisson input, paired input, and paired input with excitatory rate modulation.
For each cell type, we fitted the threshold coefficients and erfc prefactor $\alpha$ of C and G separately to the same measured firing rates by regularized least squares.

\subsection{How J accounts for regular inhibition and corrects the mean voltage}

By modulaitng a Poisson rate, we can only add to the count variance. To account for the inhibitory Fano factor below one, J models the unpaired recurrent inhibitory arrivals as a sum of independent renewal streams superimposed. Within a stream, each arrival starts a new, independently drawn interval $D=d+Y$; the stream is silent for a fixed time $d$ and then waits a random time $Y$ before spiking. The streams together supply $r_i$ events per second. Each stream has rate $\nu_{\mathrm{st}}=\eta\nu_I$, so the gamma-distributed wait has mean $\bar Y=1/\nu_{\mathrm{st}}-d$ and variance $\bar Y^2/\vartheta$, where $\vartheta$ is its shape. Both $d$, $\eta$ and $\vartheta$ are fitted to trainin data. The mean interval of 40\un{ms} comprises the fitted gap of 7.8\un{ms} and a nearly exponential wait ($\vartheta\simeq1$). Only the wait varies, so the squared coefficient of variation of the intervals is $ \mathrm{CV}_D^2=\frac{\operatorname{Var}(Y)}{\mathbb E[D]^2} =\frac{(1-\nu_{\mathrm{st}}d)^2}{\vartheta}.$

We use the power spectrum describes how the variability of the arrivals is distributed over angular frequencies $\omega$. For Poisson arrivals the spectrum of the centred train is flat, with value $r_i$. For the renewal streams it is $r_i\Phi(\omega)$, where the interval distribution determines $\Phi$ through its Fourier transform $\widehat p_D$ \cite{gerstner2014neuronal}.
For $\omega\ne0$,
$$
\widehat p_D(\omega)=\mathbb E[e^{-\mathrm{i}\omega D}]
=e^{-\mathrm{i}\omega d}
\left(1+\frac{\mathrm{i}\omega\bar Y}{\vartheta}\right)^{-\vartheta},
\qquad
\Phi(\omega)=\operatorname{Re}\!\left(
\frac{1+\widehat p_D(\omega)}{1-\widehat p_D(\omega)}\right).
$$
Expanding $\Phi$ at seconds order with $\widehat p_D = 1 -\mathrm{i}\omega\mathbb E[D]-\tfrac12\omega^2\mathbb E[D^2]+ \mathcal{O}(w^3)$, the ratio tends to $\mathrm{CV}_D^2$ at zero frequency and to one at high frequencies. Keeping the pairing and modulation terms of Eq.~\eqref{eq:G}, the change due to regular inhibition without the unpaired recurrent inhibition is
\begin{align*}
\Delta\sigma_{\mathrm{reg}}^2
&=r_i A_i^2\int_{-\infty}^{\infty}
|\widehat k_i(\omega)|^2[\Phi(\omega)-1]\,\frac{d\omega}{2\pi}
=-(1-\chi)\frac{r_i A_i^2}{2(\tau_i+\tau_m)},\\
\Delta S_V(0)&=-r_i A_i^2(1-\mathrm{CV}_D^2).
\end{align*}
At rest, $\chi\simeq0.73$ in Eq.~\eqref{eq:Jvar}. Regularity therefore removes about 27\,\% of the voltage variance contributed by unpaired recurrent inhibition under the Poisson assumption. 

Previous calculation of $\mu_0$ neglected the covariance of conductance and the voltage. Indeed, the membrane equation without spikes is
\begin{equation*}
C_m\frac{dV}{dt}=-g_L(V-E_L)-g_e(t)\,(V-E_e)-g_i(t)\,(V-E_i)-W
\label{eq:membrane_voltage}
\end{equation*}
Therefore, 
$$\bar{V}=\mu_2 = \mu_0-\frac{\sum_s\operatorname{Cov}(g_s,V)}{G_0},
\qquad
\mu_0=\frac{g_LE_L+\bar g_eE_e+\bar g_iE_i-W}{G_0},\qquad G_0=g_L+\bar g_e+\bar g_i .$$
J estimates the covariances using the linearized voltage. This gives a second-order correction because each covariance averages the product of two fluctuations. Let $x_s$ be the centered voltage fluctuation due to all arrivals of type $s$, with variance $\sigma_s^2$. It obeys
$$
\tau_m\dot x_s=-x_s+\frac{E_s-\mu_0}{G_0}(g_s-\langle g_s\rangle).
$$
Multiplying by $x_s$ and averaging gives
$$
\frac{\tau_m}{2}\frac{d}{dt}\langle x_s^2\rangle
=-\sigma_s^2+\frac{E_s-\mu_0}{G_0}\operatorname{Cov}(g_s,x_s).
$$
At stationarity the variance is constant, so $\operatorname{Cov}(g_s,x_s)/G_0=\sigma_s^2/(E_s-\mu_0)$.
The excitatory variance $\sigma_e^2$ includes rate modulation, and the
inhibitory variance $\sigma_i^2$ includes the renewal correction.

The cross terms is given by Campbell's theorem:
\begin{align*}
\Pi &=
\frac{\operatorname{Cov}(g_e,x_i)+\operatorname{Cov}(g_i,x_e)}{G_0}=\frac{c}{G_0}\int_0^\infty
\left[Q_e e^{-(t+\delta)/\tau_e} A_i k_i(t)
     +Q_i e^{-t/\tau_i} A_e k_e(t+\delta)\right]\,dt . \\
\mu_2
&=\mu_0-\frac{\sigma_e^2}{E_e-\mu_0}
           -\frac{\sigma_i^2}{E_i-\mu_0}-\Pi .
\end{align*}
Since $E_i<\mu_0<E_e$, the same-type excitatory term lowers the mean and the inhibitory term raises it. Both are present even for independent input, for which $\Pi=0$. J uses $\mu_2$ in both the quadratic threshold and the erfc argument of Eq.~\eqref{eq:erfc}, with $\alpha=1$ and ten threshold coefficients fitted per cell type.

\subsection{How J averages over neurons during a forecast}

The variance $\sigma_V^2$ describes fluctuations over time in one cell. J also accounts for the spread of mean arrival rates across cells. Let $\nu_k$ be the rate of neuron $k$ and $B_k$ indicate whether it connects to the target. Treating the rates as fixed and the connections as independent Bernoulli draws with probability $p$ gives the target's arrival rate $L_s=\sum_{k=1}^{N_s}B_k\nu_k$ and
\begin{align*}
\mathbb E[L_s]&=p\sum_k\nu_k=pN_s\nu_s=K_s\nu_s,\\
\operatorname{Var}(L_s)&=p(1-p)\sum_k\nu_k^2
=K_s(1-p)\nu_s^2(1+\mathrm{CV}_s^2).
\end{align*}
Here $\mathrm{CV}_s$ is the standard deviation of the rates across source neurons divided by $\nu_s$. Even if every source fires at the same rate, the number of inputs varies across targets, and differences in source rates further increase the spread. J predicts both dispersions from the current excitatory rate using empirical power law $\mathrm{CV}_s^2=\beta_s\bigl(\nu_E/(1\un{Hz})\bigr)^{\xi_s}$ ($\nu_E$ showed high correlation with $\mathrm{CV}_s$, but linear fit tended to give negative variance at low firing rate; we did not try cross-law with $\nu_I$). We fitted $\beta_s$ and $\xi_s$ separately for each source population on training networks.

$L_e$ and $L_i$ are treated as independent Gaussian variables and Eq.~\eqref{eq:Javg} is evaluated by Gauss--Hermite quadrature with nine nodes per axis \cite{roxin2011distribution}. All points share $\rho$, $a_e$, the stream rate $\eta\nu_I$ and the external rates. Each point has its own pair rate $c_j=\rho\min(L_{e,j},L_{i,j})$, unpaired rates and voltage moments. We compute each rate $r_{X,j}$ with Eq.~\eqref{eq:erfc} using $(\mu_{2,j},\sigma_{V,j},\tau_{V,j})$. Inhibitory targets have zero adaptation. At a stationary state the adaptation of a neuron is proportional to its rate, so the node adaptations are $W_j=W\,r_{E,j}/\sum_kw_kr_{E,k}$, solved jointly with the node rates $r_{E,j}$. At nominal physiology, the SNNs' mean excitatory rate at rest was 4.69\un{Hz}. At the same resting states, in open-loop comparison, the RS transfer function predicted 2.78\un{Hz} at the mean input and adaptation, and 4.31\un{Hz} when J averaged the response over neurons with different inputs and adaptation levels.

Overall, J explicitly represents inhibitory regularity and differences in synaptic input across neurons, allowing their effects on the population response to be examined separately. Each evaluation averages over 81 input combinations per population and solves iteratively for excitatory adaptation. This detailed description of the network comes at a computational cost (Appendix~\ref{app:cost}), while its accuracy relative to simpler models varied across conditions. In our implementation, J was substantially slower than learned models; whether this additional detail justifies its computational cost in large networks of coupled mean fields remains an open question.

\end{document}